\documentclass[aps,pra,10pt,superscriptaddress,eqsecnum,nofootinbib,showpacs,preprintnumbers]{revtex4-2}
\usepackage[utf8]{inputenc}
\usepackage{amsmath,amssymb,amsfonts,amsthm,bm}
\usepackage{xcolor}
\usepackage{graphicx,epsfig}
\usepackage{subcaption}
\usepackage{tikz}
\definecolor{nicered}{rgb}{0.7,0.1,0.1}
\definecolor{myDarkBlue}{rgb}{0,0.1,0.7}
\definecolor{tealgreen}{rgb}{0.0,0.51,0.5}
\usepackage{hyperref}
\hypersetup{colorlinks,bookmarksopen,
  bookmarksnumbered,
  citecolor={nicered},
  linkcolor={myDarkBlue},
  urlcolor={tealgreen},
  pdfstartview=FitH}

\newcommand{\beq}{\begin{equation}}
\newcommand{\eeq}{\end{equation}}
\newcommand{\bea}{\begin{eqnarray}}
\newcommand{\eea}{\end{eqnarray}}
\providecommand{\Ddot}[1]{\ddot{#1}}
\providecommand{\cross}{\times}

\usepackage{times}
\graphicspath{{Figs/}}
\usepackage{orcidlink}
\def\idkat{\orcidlink{0000-0003-4103-7937}}
\def\idbako{\orcidlink{0000-0002-3012-6144}}
\def\idkanti{\orcidlink{0000-0002-3018-5558}}

\begin{document}
\title{Black-Hole Solutions from Gauss--Bonnet Synergy with Higgs-like Vacua}
\author{Theodoros Katsoulas\idkat}
\email{th.katsoulas@uoi.gr}
\affiliation{Division of Theoretical Physics, Department of Physics, University of Ioannina, Ioannina GR-45110, Greece}
\author{Athanasios Bakopoulos\idbako}
\email{atbakopoulos@gmail.com}
\affiliation{Departamento de F\'{i}sica Te\'{o}rica, Facultad de Ciencias F\'{i}sicas, Universidad Complutense de Madrid, 28040 Madrid, Spain}
\author{Panagiota Kanti\idkanti}
\email{pkanti@uoi.gr}
\affiliation{Division of Theoretical Physics, Department of Physics, University of Ioannina, Ioannina GR-45110, Greece}
\begin{abstract}
\noindent\textbf{Abstract.} We consider a class of Einstein-scalar-Gauss-Bonnet theories in the presence of a self-interacting scalar potential $V(\phi)$
having a Higgs-like form. We consider both signs of the coupling constant $\lambda$ and a variety of forms for the coupling
function of the scalar field to the Gauss-Bonnet term, and look for static, spherically-symmetric black-hole solutions. 
We perform a comprehensive study of the space of solutions, and present a variety of different classes of
black holes. For a negative-definite Higgs potential, pseudo-asymptotically-flat solutions characterised by oscillatory scalar
tails and asymptotically-anti de Sitter solutions emerge. For a positive-definite Higgs potential, we determine two more distinct families
of black holes with an asymptotically-de Sitter and asymptotically-flat behaviour, respectively. In each family of solutions, the asymptotic behaviour of the scalar field is associated with an extremal point of its potential, which in turn plays a decisive role in determining the form of the gravitational background. 
We develop different variants of the old no-hair theorem that underline the synergy of the Gauss-Bonnet term with the potential in the
emergence of scalarised black-hole solutions. 
\end{abstract}
\maketitle

\section{Introduction}\label{sec:introduction}

Despite the remarkable success of General Relativity (GR) in describing gravitational phenomena, a fundamental theory of gravity is still lacking. In the quest for such a theory, a particularly fruitful approach has been to consider generalised gravitational theories in which the Einstein-Hilbert action is supplemented by additional fields and/or higher-curvature terms. Viewed as effective theories of gravity, these theories may remain in close contact with GR in the weak-field limit while allowing for substantial deviations from it in regimes of strong curvature (see, e.g.~\cite{Stelle,Review-Sotiriou,Review-Berti}). One may therefore ask whether such deviations could be manifested not only in the near-horizon regime of a black hole but also in the asymptotic form of its gravitational background.

The most widely studied family of localised solutions in the framework of generalised gravitational
theories are black holes, with the first paradigms being derived more than fifty years ago
\cite{Conformal, Conformal_2}. A plethora of additional solutions were subsequently derived
\cite{Skyrmions, Gibbons, Callan, YM, Campbell, YM_2,  Campbell_2, Skyrmions_2, Campbell:1991, Mignemi, YM_3,
YM_4, Kanti1995, DBH, Kanti_1996, Torii, DBH_2, Winstanley:1998, Kanti-Win, Guo, Guo_2, Guo_3, Kleihaus,
Yunes2011, Kleihaus_2, Pani, Pani_2, Herdeiro, Ayzenberg, Kunz} (for a more
complete list, see the reviews \cite{Win-review, Charmousis-rev, Herdeiro-review, Blazquez,BlazquezReview2026}), which
were shown to possess either scalar or non-Abelian “hair” or both. Under the assumptions entering the well-known no-hair theorems \cite{NH-scalar,NH-scalar_2,Bekenstein}, the presence of a non-trivial scalar field outside a black-hole horizon is excluded. In generalised gravitational theories, however, the couplings of the additional fields to gravity, or to other matter fields, may allow for the evasion of these theorems and for the emergence of new types of black-hole solutions (see also \cite{DorlisNoHair2023,CapuanoNoHair2023}). After the revival of the Horndeski \cite{Horndeski} and Galileon \cite{Galileon} theories,
the no-hair theorems were reformulated \cite{SF, HN} but were again shown to be evaded by an even
larger number of black-hole solutions (for an indicative only list of works, see
\cite{SZ, Babichev, SZ_2, Charmousis, Benkel_2, ABK, ABK_2, Doneva, Silva, Bhatta_2, Motohashi,  Radu, Radu_2,
Doneva-Papa, Barack, Witek2018, Minamitsuji-Ikeda_Dec2018, Cunha, Fernandes, Brihaye_Feb2019, Doneva-massive,
Macedo_potential, Benkel2018, Myung_Mar2019, Minamitsuji-Ikeda_Dec2018_2, Saravani-Sotiriou, Charmousis:2019vnf,
Konoplya-Pappas-Zhidenko, Tattersall, Ikeda-Nakamura-Minamitsuji, Aelst, Bernardo:2019yxp, Collodel:2019kkx,
Delgado:2020rev, Antoniou:2021, BCKL, Antoniou:2022, Papageorgiou, Latosh,Cano-Ruiperez}). The freedom in the choice of the gravitational and matter sectors of the theory has also led to the construction of hairy black holes of very diverse characteristics \cite{BN2023,KMP2023,Junior2026,Karakasis3D2023,KarakasisEH2022}, including black holes with an independent, primary scalar hair \cite{BCKLN,BCN2024,BNI2026}. The conditions under which non-trivial scalar-field configurations may coexist with a particular form of the gravitational background, as well as the implications of the presence of scalar hair for black-hole thermodynamics, have also been the subject of recent investigations \cite{BCChN2026,BallesterosOrtin2024,BCKThermo2024,CDMP2023,BKRegular2026,OrtinZatti2025}.

A significant number of the aforementioned black-hole solutions arise in the context of the Einstein-scalar-Gauss-Bonnet
(EsGB) theory, a popular type of generalised gravitational theory which may be linked to either higher-dimensional
versions of GR, such as Lovelock theory \cite{Lovelock}, or the four-dimensional superstring effective theory \cite{Zwiebach, Gross, Metsaev,CanoString2022}.
The EsGB theory includes, apart from the Einstein-Hilbert term, the quadratic gravitational Gauss-Bonnet (GB) term and a
scalar field with a direct coupling to the GB term. As the form of the coupling function between the scalar field and the GB term is
not a priori fixed, the EsGB theory comprises in fact a whole class of gravitational theories. A number of seminal black-hole
solutions, for instance \cite{DBH, Kanti_1996, Torii, Babichev, ABK, Doneva, Silva} and many more, were derived in the
context of this class of theories. The quadratic GB term, kept in the theory only via its coupling to the scalar field since
it is a topological quantity in four dimensions, `returns the favour' by supporting a regular, non-trivial scalar field outside
the horizon of the black-hole solution. As was demonstrated in \cite{ABK_2}, both analytically and numerically, the emergence of black-hole solutions with non-trivial scalar hair is not restricted to any particular form of the coupling function. In fact, the EsGB theory is a particularly rich gravitational theory as the spectrum of compact solutions that
arise in its framework include not only black holes but also wormholes and particle-like solutions (see, for
example, \cite{KKK1, KKK1_2, ABKKK, KKK2}). Of particular interest in this class of theories is the emergence of scalarised black holes through spontaneous scalarisation (for a recent review, see \cite{Doneva2024Scalarization}), although the appearance of non-trivial scalar hair is by no means restricted to this mechanism. Recent works have considerably enriched our understanding of the space of scalarised solutions, the role of the scalar-GB coupling function and the thermodynamic properties of the resulting branches \cite{ZouNonlinear2026,StaykovRotating2025,HerdeiroPhase2026,BallesterosCharge2026,EricesKiorpelidi2026}. A considerable effort has also been devoted to the stability of these solutions, their quasinormal-mode spectra and the dynamical formation of scalar hair \cite{BlazquezInstabilities2024,MinamitsujiStability2024,ThaalbaRicci2025,KhooQNM2025,BlazquezQNM2025,BlazquezHierarchy2026,CapuanoBinaries2026,BlazquezRadial2022,BlazquezSpectrum2025}.

The minimal EsGB theory, comprising the Ricci term, the GB term and a scalar field, can be supplemented by
additional terms or fields. The emergence of black-hole solutions in the presence of a cosmological constant, either
positive or negative, with a corresponding asymptotic (Anti) de Sitter behaviour has been intensely investigated and
debated \cite{Narita, Winstanley:2002, Martinez-deSitter, Harper, Martinez,
Martinez_2, Winstanley-Nohair_2, Radu:2005, Bhatta2007, Hosler, Kolyvaris, Kolyvaris_2, Anabalon, Martinez_3,
Ohta_2, Ohta_3, Ohta_4, Ohta, Saenz, Caldarelli, Gonzalez, Gaete, Gaete_2, Giribet, BenAchour, Hartmann, Hartmann_2,
BAK, BHR, Brihaye_holo, BKP}. More recent analyses have addressed the scalarisation of black holes on de Sitter and Anti de Sitter backgrounds, as well as the influence of a cosmological background on the scalar hair itself \cite{YangMassiveDS2022,XuDS2024,ZhangChargedAdS2026,BabichevCosmic2025,GlavanJaramillo2026}. In general, the presence of a negative cosmological constant has been found to be favourable to the existence of static scalarised black holes. On the other hand, the emergence of
a solution with a de Sitter asymptotic behaviour, when a positive cosmological constant is included in the theory, is not so
straightforward, as a second regular horizon, the cosmological one, needs to be formed.  As it was analytically demonstrated
in \cite{BAK}, the presence of a negative cosmological constant facilitates the evasion of the no-hair theorem and
thus the emergence of scalarised black holes, whereas a positive cosmological constant enhances the range of validity
of the no-hair theorem. This result helps us understand why the construction of black-hole solutions with a regular cosmological horizon is considerably more restrictive. 

In an attempt to create a more realistic field theory, the constant contribution of energy can be replaced by a self-interacting potential for the scalar field. In the context of the EsGB theory, the role of this potential in the evasion of the no-hair theorem is of particular interest: under appropriate conditions, a negative contribution to the energy density may facilitate the emergence of scalarised black holes, whereas a positive one may render it more difficult. There is, however, one more aspect of this problem that deserves special attention. The value that the scalar field adopts far away from the black-hole horizon determines whether a non-vanishing contribution to the potential energy is left at large distances and may, in consequence, dictate the asymptotic form of the gravitational background itself. The emergence of an effective cosmological constant has in fact been investigated in other classes of generalised gravitational theories \cite{BKMNP2024,CharmousisLambda2026}. In the context of the EsGB theory, a number of works have also appeared in which a scalar potential was included \cite{Doneva-massive,Macedo_potential,Brihaye-Ducobu,Babichev:2022,Thaalba}. In most such studies, the focus was on a particular class of scalarised solutions and the desired asymptotic behaviour of the metric or scalar field served as an input in their construction. It would therefore be of interest to investigate how the different extrema of a given scalar potential, and the manner in which they are approached, are related to the emergence of distinct classes of black-hole solutions within the same theory. 

In a previous work of ours \cite{BKP2}, after studying asymptotically-flat black holes \cite{ABK, ABK_2} and solutions in the 
presence of a cosmological constant \cite{BAK, BKP}, we addressed the case where a self-interaction scalar potential
was added to the EsGB theory. We considered a variety of forms for the coupling function between the scalar field and 
the GB term and polynomial forms for the self-interaction potential. Interestingly, scalarised black-hole solutions were found,
for every form of the coupling function employed, but only for a negative-definite potential. The scalar field always reduced to
a vanishing value at asymptotic infinity where the metric naturally adopted an asymptotically-flat behaviour. The question of whether a different form of the potential could allow for the emergence of additional families of black-hole solutions, characterised by a different asymptotic behaviour, remained open.

In the context of this work, we return to the study of the EsGB theory with a self-interacting scalar potential. This time,
a Higgs-like form will be used for the scalar potential, a form which is not only well-motivated by particle-physics models but
one that is also much richer in its profile compared to the monotonic polynomial forms employed in \cite{BKP2}. 
We will look for spherically-symmetric, scalarised black-hole solutions and, to this end, we will use several different forms for the coupling function of the scalar field to the GB term and consider both signs of the self-interaction potential. We will first let the metric functions and scalar field evolve freely from the black-hole horizon towards large distances in an attempt to identify the different types of solutions that may naturally emerge. We will then determine the families of solutions satisfying the appropriate asymptotic or outer-horizon regularity conditions, as dictated by the form of the gravitational background. In this way, we will demonstrate the emergence of multiple families of solutions exhibiting asymptotically-flat, asymptotically (Anti) de Sitter and, quite interestingly, pseudo-asymptotically-flat behaviour characterised by oscillatory scalar tails. In all cases, these classes
of black holes will be connected to the asymptotic behaviour of the scalar field itself, as dictated by the form of its
potential, and the energy remnant that leaves behind. We will therefore focus on the scalar potential, and investigate
the aspects of its profile that allow for the emergence of these black-hole solutions. To this end, variants of the no-hair
theorem will be formulated, and useful constraints on the profiles of the coupling function and scalar potential will be derived.
By employing these constraints, we will seek to explain why certain types of solutions are much more readily obtained than others and to elucidate the role of the extrema of the scalar potential in our present analysis as well as in \cite{BKP2}.

The outline of this work is as follows: in Section~\ref{sec:theory}, we present our theoretical framework and the field equations. In Section~\ref{sec:negative},
we proceed to derive the families of pseudo-asymptotically-flat and asymptotically-Anti de Sitter black-hole
solutions emerging for a negative-definite scalar Higgs potential whereas solutions with either a de Sitter or flat
asymptotic behaviour, arising for a positive-definite Higgs potential, are derived in Section~\ref{sec:positive}.
In Section~\ref{sec:criteria}, we turn to the no-hair theorem and formulate several variants of it in an attempt to justify the observed link
between the form of the potential, the asymptotic behaviour of the scalar field and the ensuing form of the gravitational
background. We present our Conclusions in Section~\ref{sec:conclusions}. 

\section{The Theoretical Framework}\label{sec:theory}
In this work, we will study a family of general higher-curvature gravitational theories that include a scalar field
$\phi$ coupled to the quadratic Gauss-Bonnet term $\mathcal{R}^2_{GB}$. Hence, the theory will have the following form 
\beq
\mathcal{S}=\frac{1}{2}\int d^{4}x \,\sqrt{-g} \,\Big[\frac{R}{8\pi G}-\frac{1}{2}\,\partial_{\mu}\phi\partial^{\mu}\phi + f(\phi)\mathcal{R}^2_{GB} - V(\phi) \Big],
\eeq
where $f(\phi)$ is the coupling function between the scalar field and the Gauss-Bonnet term and $V(\phi)$ is the
self-interacting scalar potential. By setting $V(\phi)=2\Lambda$ in units $8\pi G=1$, we obtain the EsGB theory with a cosmological constant studied
in previous works \cite{Hartmann, BAK}. Here, we will consider a non-constant form of the scalar potential in
an attempt to build more realistic and physically interesting scalarised black-hole solutions.

\par The variation of the action with respect to the metric $g_{\mu\nu}$ and the scalar field $\phi$ leads to the gravitational field equations and the scalar field equation, respectively. These have the following form 
\beq 
\begin{split}
    R_{\mu\nu}-\frac{1}{2}\,g_{\mu\nu}\,R &= \frac{1}{2}\,\partial_{\mu}\phi\partial_{\nu}\phi - \frac{1}{2}\,g_{\mu\nu}\,\Bigl[\frac{1}{2}(\partial_{\rho}\phi)^2 + V(\phi)\Bigr]\\ &-\frac{1}{2}\,(g_{\lambda\mu}g_{\rho\nu} + g_{\rho\mu}g_{\lambda\nu})\nabla_{\gamma} \big[\tilde{R}^{\rho\gamma}_{\;\;\;\;\alpha\beta}\eta^{\kappa\lambda\alpha\beta}\nabla_{\kappa}f(\phi)\big],
\end{split}
\label{1} 
\eeq
\beq
\nabla^2 \phi + \dot{f}(\phi) \mathcal{R}^{2}_{GB} - \dot{V}(\phi)=0. \label{scalar-eq}
\eeq
In the scalar field equation, the dot over the coupling function and the scalar potential symbolizes the derivative with respect to the scalar field $\phi$. For simplicity in our notation, we have also set $c=8\pi G=1$.

In the context of this work, we will seek static and spherically-symmetric black-hole solutions with a non-trivial
scalar hair. Thus, in what follows, we will use the following form of the line-element
\beq
ds^2 = -e^{-2\delta(r)} N(r)\,dt^2 + \frac{dr^2}{N(r)} + r^2(d\theta^2 + \sin^2{\theta}\,d\varphi^2)
\label{line-element}
\eeq
with
\beq
N(r)=1-\frac{2m(r)}{r}.
\eeq
We note that by setting $e^{A(r)}= e^{-2\delta(r)}\,N(r)$ and $e^{B(r)}= \frac{1}{N(r)}$, one may easily recover the form of line-element
employed in \cite{BAK}. The reason for adopting a different form of ansatz for the spacetime line-element is the fact
that this new form works much better with the numerical integration code in the presence of a self-interacting
scalar potential.  

In addition, we will assume that the scalar field shares the same symmetries with the metric and therefore write $\phi=\phi(r)$. Replacing the line-element (\ref{line-element}) into the equations of motion and using the symmetries, we obtain the following system of field equations
\beq
\begin{split}
  &2r^5 V+8r m'\,\bigl[-r^2+4(r-3m)\dot{f}\phi'\bigr]+\phi'\bigl[-32m\dot{f}\,(r-3m)+r^4\phi'\,(r-2m)\bigr]\\&
  +32rm(r-2m)\,(\dot{f}\phi'' + \Ddot{f} \phi'^2)=0,
  \end{split}
\label{eq:tt}
\eeq

\vskip -0.2cm
\beq
\begin{split}
&2r^5 V-8r^3\bigl[(r-2m)\delta'+m'\bigr]+32(r-3m)\dot f\,\phi'\big[-m(1+2r\delta')+r(r\delta'+m')\bigr]\\&-r^4(r-2m)\phi'^2=0,
\end{split}
\label{eq:rr}
\eeq

\vskip -0.2cm
\beq
\begin{split}
  \hspace*{1.0cm} & r^4\,(r-2m)^2(r \phi'' +2 \phi') + \phi' r^4 (r-2m)\,\bigl[2 (m-m' r) -\delta' r (r-2m)\bigr] -r^6 \dot V (r-2m)\\&
  + 16 \dot f\bigl\{-(m-m' r)(r-3m)\bigl[\delta' r (r-2m)-(m-m' r)\bigr] + m (m-m' r)^2\\& + mr^2 (r-2m)^2(\delta''-\delta'^2)
  +m (r-2m)\bigl[r^2 m''+2 (m-m' r)(1+\delta' r)\bigr]\bigr\}=0.
\end{split}
\label{eq:phi}
\eeq
In particular, eqs. \eqref{eq:tt}-\eqref{eq:rr} are the $(tt)$ and $(rr)$ components, respectively, of the gravitational field equations while \eqref{eq:phi} is the scalar field equation. The $(\theta\theta)$ component does not lead to an independent equation, and thus it is not shown here, nevertheless it may be combined with the aforementioned scalar field equation to yield an alternative differential equation that involves the second derivative of only the scalar field, namely
\beq
\begin{split}
  &-r^5\bigl[r^2-4(r-2m)\dot{f}\phi'\bigr]\dot{V}+r^3\bigl[r^2-4(r-2m)\dot{f}\phi'\bigr]\bigl[-\bigl(m(2-2r\delta')+r(-2+r\delta'+2m')\bigr)\phi'\\&+r(r-2m)\phi''\bigr]+4\dot{f}\bigl\{rm\bigl[4(m-rm')+r^2(r-2m)\phi'^2\bigr]+4\bigl[m-rm'-r(r-2m)\delta'\bigr]\\& \cross \bigl[(m-rm')(r-4\dot{f}\phi')+m\bigl(r-4(r-2m)(\dot{f}\phi'' +\Ddot{f} \phi'^2)\bigr)\bigr] + 2r^4mV\bigr\}=0.
\end{split}
\label{eq:new}
\eeq
In this way, in order to find a complete solution which describes a regular black hole with scalar hair, we need to solve two first-order differential equations for the metric functions $m=m(r)$ and $\delta=\delta(r)$ and a second-order differential equation for the scalar field $\phi=\phi(r)$, with the coupling function $f=f(\phi)$ and scalar potential $V=V(\phi)$ taking on specific, chosen forms. 

\par Due to the complexity of the equations, the aforementioned coupled set of differential equations may be solved only through numerical integration. To this end, we need appropriate boundary conditions for the three unknown functions, which will follow from the near horizon expansions of the metric and scalar field. Demanding that $g_{tt}$ vanishes and $g_{rr}$ diverges at the black-hole horizon while the scalar field remains finite, we  write the following near-horizon expansions 
\begin{equation}
\begin{aligned}
m(r)&=\frac{r_h}{2}+m_1(r-r_h)+m_2(r-r_h)^2+\cdots,\\
\delta(r)&=\delta_0+\delta_1(r-r_h)+\cdots,\\
\phi(r)&=\phi_h+\phi_1(r-r_h)+\phi_2(r-r_h)^2+\cdots. \label{expansion}
\end{aligned}
\end{equation}
Substituting the above expressions in the field equations, we may extract constraints that determine order-by-order
the expansion coefficients in terms of the horizon parameters $(r_h, \delta_0, \phi_h)$, once the functions $f$ and $V$ have been specified. Note that, as we need to integrate two first-order and one second-order ODE, we need in total four initial values at the black-hole horizon. The remaining quantity $\phi_1$ is fixed, up to a choice of branch, by the requirement of regularity at the horizon. In order to derive the latter, we first find from Eq. \eqref{eq:tt}  the first-order parameter $m_1$
\beq
      m_1=\frac{r_h^3V_h+4\dot f_h\phi_1}
 {4\bigl(r_h+2\dot f_h\phi_1\bigr)},  \label{eq:m1}
 \eeq
which, when employed in Eq. \eqref{eq:new}, leads to the expression of $\phi_1$
\beq
    \phi_1= 
\frac{\mathcal A\pm(2-r_h^2V_h)\sqrt{\mathcal{F}}}
{4\dot f_h\bigl[-V_h(r_h^4-16\dot f_h^2)+2r_h^2(1-2\dot f_h\dot V_h)\bigr]},
\label{eq:phi1}
\eeq 
where
\beq
\begin{split}
\mathcal A={}&{-2r_h^3+r_h^5V_h-48r_hV_h\dot f_h^2
+8r_h^3V_h^2\dot f_h^2+8r_h^3\dot f_h\dot V_h,}\\
\mathcal{F}={}&r_h^6+32r_h^2(r_h^2V_h-3)\dot f_h^2
+64V_h(r_h^2V_h-12)\dot f_h^4+192r_h^2\dot f_h^3\dot V_h, \label{eq:F}
\end{split}
\eeq
with $V_h=V(\phi_h)$, $\dot V_h=\dot V(\phi_h)$ and $\dot f_h=\dot f(\phi_h)$. The quantity $\mathcal{F}$ should be non-negative as it appears under a square root: respecting this constraint determines the range of values of the parameters for which a real value of $\phi_1$ may be obtained. For a regular, non-extremal black-hole horizon with a static region immediately outside it, we must in addition have $N'(r_h)=(1-2m_1)/r_h>0$ and finite expansion coefficients. These conditions constrain the parameter space, but the existence of a regular solution over the whole exterior radial regime can only be established by the subsequent integration of the field equations. Also, the value of $\delta_0$ may be fixed by demanding
a particular value of $g_{tt}$ in an asymptotic regime;  this is due to the fact that it is only the first derivative of the function
$\delta(r)$ that appears in the equations of motion and not the function itself.

Additional parameters arise in the theory from the form of the coupling function $f(\phi)$ and the scalar potential $V(\phi)$.  A variety of forms will be assumed for $f(\phi)=\alpha ({e^{\phi},\phi,\phi^2,\phi^3,\phi^4,e^{-\phi}})$, with a common coupling parameter $\alpha$ being involved in all of them. In the context of this work, the self-interacting scalar potential will be chosen to have the Higgs-like form
\begin{equation}
V(\phi)=\frac{\lambda}{4}\,(\phi^2-v^2)^2\,, \label{eq:Higgs}
\end{equation}
with $\lambda$ a self-coupling constant and $v$ the constant, vacuum expectation value of the scalar field. A simple analysis reveals the existence of three extremal points for the potential, i.e. at $\phi=0$ and $\phi=\pm v$. The nature of these extremal points depends solely on the sign of the coupling parameter $\lambda$, which a priori is not definite. In what follows, we will consider both cases, i.e. with $\lambda<0$ and  $\lambda>0$, and investigate the type and properties of black-hole solutions that emerge.

The numerical integration of the field equations \eqref{eq:tt}--\eqref{eq:rr} and \eqref{eq:new} starts slightly outside the black-hole horizon, at $r=r_h(1+\epsilon)$, where the initial values of the metric functions and the scalar field are determined through their near-horizon expansions. The parameter $\epsilon$, with a default value of $10^{-5}$, may be adjusted automatically according to the near-horizon expansion coefficients. Throughout our analysis, we set $r_h=1$ for simplicity. Our numerical framework also employs a compactified radial coordinate which, for the choice $x=2-r_h/r$, maps the exterior region of solutions that extend to spatial infinity onto the finite interval $1\leq x<2$, with spatial infinity corresponding to $x=2$. In the presence of a cosmological horizon at $r=r_c$, the radial integration is restricted to the region between the two horizons. For clarity, all numerical profiles presented below are displayed in terms of the physical radial coordinate $r$, normalised by the horizon radius.

In order to investigate the different types of solutions that emerge, we first solve an initial value problem: for given values of the parameters of the theory, we choose a value of $\phi_h$ and, with the corresponding value of $\phi_1$ determined as above, allow the scalar field and the metric functions to evolve freely outwards. In this way, we may determine the parts of the parametric space in which the scalar field spontaneously approaches a particular extremal point of its potential. In order to derive the families of solutions with a prescribed asymptotic form of the gravitational background, we employ a shooting procedure, adjusting the value of the horizon parameter $\phi_h$ until the appropriate boundary conditions are satisfied. For the asymptotically-flat and asymptotically Anti de Sitter solutions, these conditions are imposed at spatial infinity, whereas for the regular de Sitter black-hole solutions we demand the regularity of both the scalar field and the metric functions at the cosmological horizon. The corresponding limiting behaviour of the scalar field will be discussed in each case below.

\section{Black-Hole Solutions for \texorpdfstring{$\lambda < 0$}{lambda < 0}}\label{sec:negative}

\begin{figure}[t!]
  \centering
   \begin{subfigure}[b]{0.48\textwidth}
    \includegraphics[width=\linewidth]{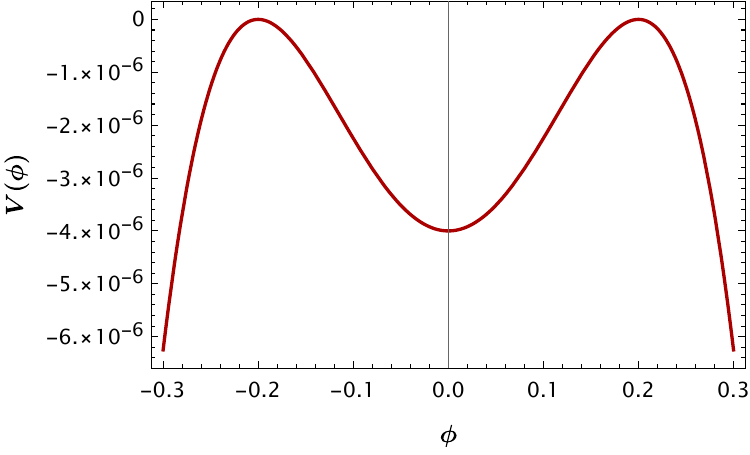}
    \caption{}
  \end{subfigure}
  \hfill
  \begin{subfigure}[b]{0.48\textwidth}
    \includegraphics[width=\linewidth]{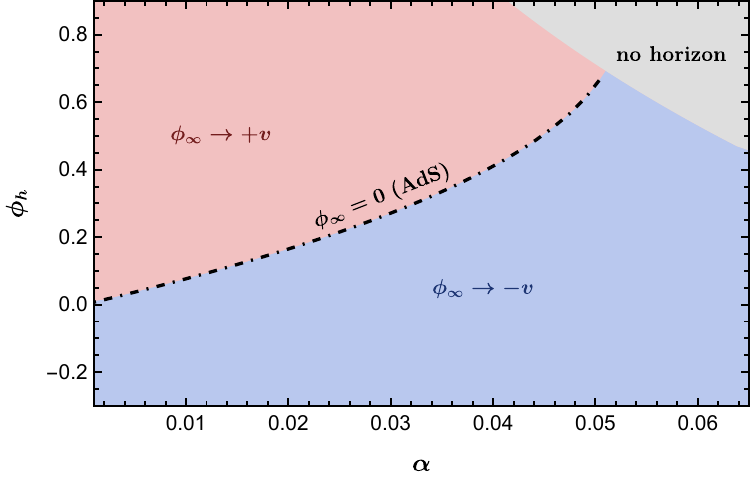}
    \caption{}
  \end{subfigure}
  \caption{(a) The Higgs potential $V(\phi)$ in terms of $\phi$, for $\lambda=-0.01$ and $v=0.2$,  and (b) the
  corresponding parametric space $(\phi_h, \alpha)$ for the indicative coupling function $f(\phi)=\alpha e^\phi$.
  The upper (pink) and lower (blue) areas describe black-hole solutions where the scalar field approaches
  asymptotically the vev values $\phi_\infty = +v$ and $\phi_\infty = -v$, respectively; the dotted-dashed line
  describes the AdS solutions with $\phi_\infty\simeq 0$, whereas in the upper-right (grey) area, the near-horizon conditions do not allow for a black-hole solution.}
  \label{fig:Higgs_negative}
    \end{figure}

We start our study by focusing on the case where the potential parameter is negative, i.e. $\lambda<0$. The form of the
potential in this case is depicted in Fig. \ref{fig:Higgs_negative}(a), for the indicative values $\lambda=-0.01$ and $v=0.2$.
We note that in this case the extremal point $\phi=0$ is a minimum whereas the points $\phi=\pm v$ correspond to
maxima of the scalar potential.

We studied a plethora of EsGB theories where the coupling function assumed a variety of forms, namely
$f(\phi)= \alpha\,(e^{\phi},\allowbreak\phi,\allowbreak\phi^2,\allowbreak\phi^3,\allowbreak\phi^4,\allowbreak e^{-\phi})$. Once the values of the scalar potential
parameters $(\lambda, v$) have been chosen, the positivity condition of the $\mathcal{F}$ quantity, defined in \eqref{eq:F},
determines, for a fixed $\phi_h$, the range of the coupling parameter $\alpha$, and vice versa, for which a real near-horizon slope may be obtained. The parametric space explored in our analysis, for the indicative coupling function $f(\phi)=\alpha e^\phi$ and parameter values
$\lambda=-0.01$ and $v=0.2$, is presented in Fig.  \ref{fig:Higgs_negative}(b), and depicts the emerging types of black-hole
solutions classified by the asymptotic value of the scalar field adopted at large distances from the horizon. The different types
of solutions found are discussed in detail below.

\subsection{Black-Hole Solutions with Oscillatory Scalar Tails}\label{sec:oscillatory}

\begin{figure}[t!]
  \centering
   \begin{subfigure}[b]{0.48\textwidth}
    \includegraphics[width=\linewidth]{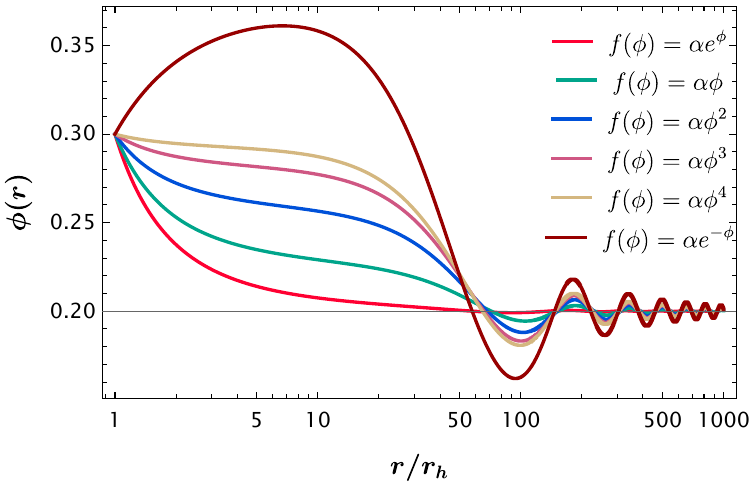}
    \caption{}
  \end{subfigure}
  \hfill
  \begin{subfigure}[b]{0.48\textwidth}
    \includegraphics[width=\linewidth]{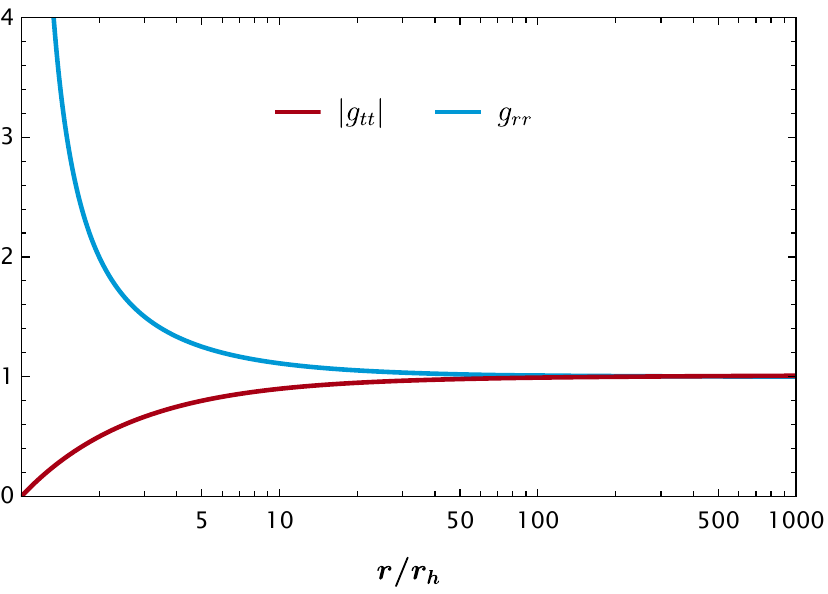}
    \caption{}
  \end{subfigure}
  \caption{(a) The solution for the scalar field $\phi(r)$ in terms of $r$, for different forms of the coupling function
  $f(\phi)$, for $\lambda=-0.01$, $v=0.2$ and $\alpha=0.01$,  and (b) the $|g_{tt}|$ and $g_{rr}$ metric components,
  for the indicative coupling function $f(\phi)=\alpha e^{\phi}$ and the same parameter values.}
  \label{fig:scalar_pseudo_flat}
    \end{figure}

In this class of black holes, the scalar field approaches at large distances the maximal points of the
scalar potential which, for $\lambda<0$, are located at $\phi=+v$ and $\phi=-v$, as shown in
Fig. \ref{fig:Higgs_negative}(a). These black-hole solutions correspond to the upper (pink) and lower (blue) areas,
respectively,  of the parametric plot of Fig.  \ref{fig:Higgs_negative}(b).
In Fig. \ref{fig:scalar_pseudo_flat}(a), we present the solution for the scalar field for a variety of forms of the coupling function
$f(\phi)$, and for the indicative values $\lambda=-0.01$, $v=0.2$ and $\alpha=0.01$. We observe that the scalar field
solution remains regular over the whole radial regime and approaches, for this range of values of $\phi_h$, the local maximal
value $\phi=+v$ through a series of oscillations of decreasing amplitude.  Note that no boundary condition, i.e. a particular form or value, has a priori been
imposed on $\phi$ at large distances; as a result, the value $\phi_\infty=+v$ is spontaneously adopted by the scalar field
far away from the black-hole horizon in this part (pink area) of the parametric space of the theory. The same holds for the
emergence of solutions with $\phi_\infty=-v$ (in the blue area) once the proper values of $\phi_h$ have been chosen.

\begin{figure}[t!]
  \centering
  \begin{subfigure}[b]{0.48\textwidth}
    \includegraphics[width=\linewidth]{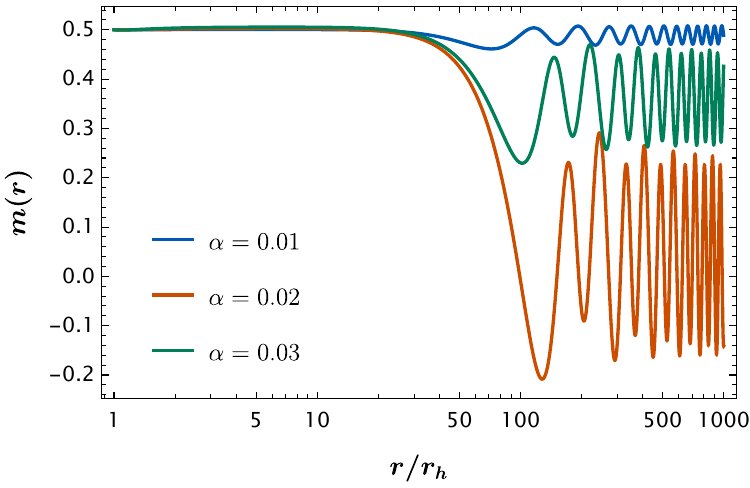}
    \caption{}
  \end{subfigure}%
  \hfill
  \begin{subfigure}[b]{0.48\textwidth}
    \includegraphics[width=\linewidth]{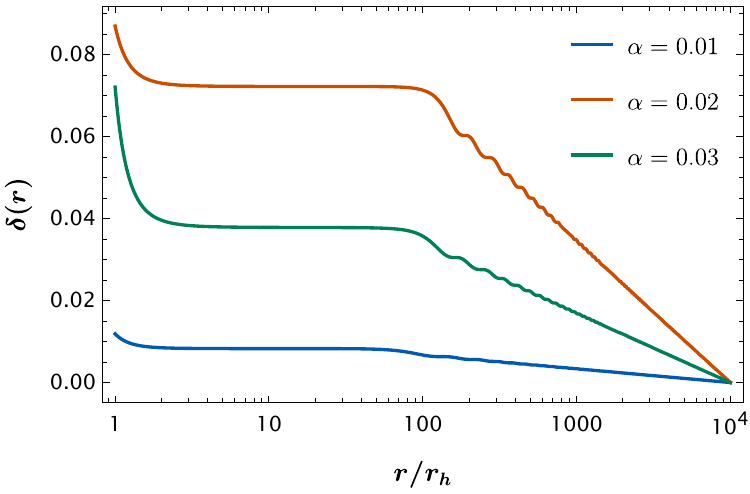}
    \caption{}
  \end{subfigure}
  \caption{The metric functions (a) $m(r)$ and (b) $\delta(r)$ in terms of $r/r_h$,
  for three indicative black-hole solutions with $\alpha=0.01$, $0.02$ and $0.03$.}
  \label{fig:md-pseudo-flat}
\end{figure}

Turning now to the form of the gravitational background, we present in
Fig.~\ref{fig:scalar_pseudo_flat}(b) the solutions for the two metric components $|g_{tt}|$ and $g_{rr}$,
for the indicative coupling function $f(\phi)=\alpha e^\phi$ and the same values of the parameters of the
theory. We observe that, as we move away from the black-hole horizon, both metric components seem to
approach unity, a behaviour characteristic of an asymptotically-flat black-hole solution. Such a behaviour
would in fact be anticipated since, for either of the two values $\phi_\infty=\pm v$ adopted by the scalar
field at large distances, the scalar potential vanishes. A closer inspection, however, of the two metric
functions $m(r)$ and $\delta(r)$, in terms of which the line-element \eqref{line-element} is written,
reveals a somewhat different picture. In Fig.~\ref{fig:md-pseudo-flat}(a,b), we present the profiles of
these two functions, respectively, for three indicative values of the coupling parameter $\alpha$.
We observe that both functions remain practically constant over an intermediate range of values of $r$.
At larger distances, however, where the scalar field starts oscillating around its asymptotic value, the
mass function $m(r)$ also oscillates around a mean value whereas $\delta(r)$ decreases slowly with $r$.

In an attempt to justify the above behaviour, let us return to the scalar-field equation
\eqref{scalar-eq}. At large distances from the black-hole horizon, where the contribution of the GB term
may be ignored, we may assume, as a first approximation, that the spacetime is flat. Setting
$\phi(r)=\phi_\infty+\varphi(r)$, with $\phi_\infty=\pm v$ and $|\varphi|\ll v$, we obtain, to first order in
$\varphi$,
\beq
\varphi''+\frac{2}{r}\,\varphi'+k^2\varphi\simeq 0\,,\qquad
k^2\equiv -\ddot V(\phi_\infty)=2|\lambda|v^2\,.
\label{eq-phi1}
\eeq
Since $\ddot V(\phi_\infty)<0$, the scalar field approaches either maximum in an oscillatory way,
in agreement with Fig.~\ref{fig:scalar_pseudo_flat}(a). Indeed, we readily find
\beq
\phi(r)\simeq\phi_\infty+\frac{A}{r}\,\sin(kr+\Theta)\,,
\label{asym-2}
\eeq
where $A$ and $\Theta$ are integration constants. Employing now Eq.~\eqref{asym-2} in the two gravitational
equations \eqref{eq:tt} and \eqref{eq:rr}, we find, to leading order, that $m'\simeq r^2(\varphi'^2-k^2\varphi^2)/8$
and $\delta'\simeq-r\varphi'^2/4$. We observe that the non-oscillating parts of the kinetic and potential terms
cancel each other in $m'$ whereas only the kinetic term contributes to $\delta'$. Integrating with respect to
$r$, we then obtain
\beq
m(r)\simeq M_0+\frac{kA^2}{16}\,\sin(2kr+2\Theta)\,,\qquad
\delta(r)\simeq C-\frac{k^2A^2}{8}\,\ln\left(\frac{r}{r_0}\right)\,,
\label{md_approx}
\eeq
where $M_0$ and $C$ are integration constants and $r_0$ is a reference radius.

The above results account for the behaviour of both metric functions depicted in
Fig.~\ref{fig:md-pseudo-flat}(a,b). We note that the oscillations of the mass function,
although quite pronounced in the solutions presented in Fig.~\ref{fig:md-pseudo-flat}(a), are hardly
discernible in the profile of $g_{rr}$. This is due to the fact that it is the ratio $m(r)/r$ that enters in the expression for
$N(r)$ and, as a result, $g_{rr}$ approaches unity despite the oscillations of $m(r)$. The same conclusion,
however, cannot be drawn for $|g_{tt}|$. Any constant contribution to $\delta(r)$, such as $C$ in Eq.~\eqref{md_approx},
may always be absorbed in a redefinition of the time coordinate, nevertheless, the second, $r$-dependent term
will still be present. However, due to the logarithmic dependence of this term on the radial coordinate
and the small value of its coefficient, the variation of the metric function
$\delta(r)$ at large distances is extremely slow, as one may easily observe
from Fig.~\ref{fig:md-pseudo-flat}(b), particularly for solutions with small
$\alpha$. This explains why the corresponding deviation of the metric
component $|g_{tt}|$ from unity is hardly discernible on the scale of
Fig.~\ref{fig:scalar_pseudo_flat}(b), thus giving the impression of an
asymptotically-flat gravitational background. The precise asymptotic forms of $\delta(r)$ and $m(r)$ would require a self-consistent solution of the coupled set of equations. The above leading-order analysis, however, reveals the inconsistency of the initial assumption of asymptotic flatness for $A\neq 0$, in agreement with the numerical behaviour depicted in Fig.~\ref{fig:md-pseudo-flat}.

\begin{figure}[t!]
  \centering
  \begin{subfigure}[b]{0.48\textwidth}
    \includegraphics[width=\linewidth]{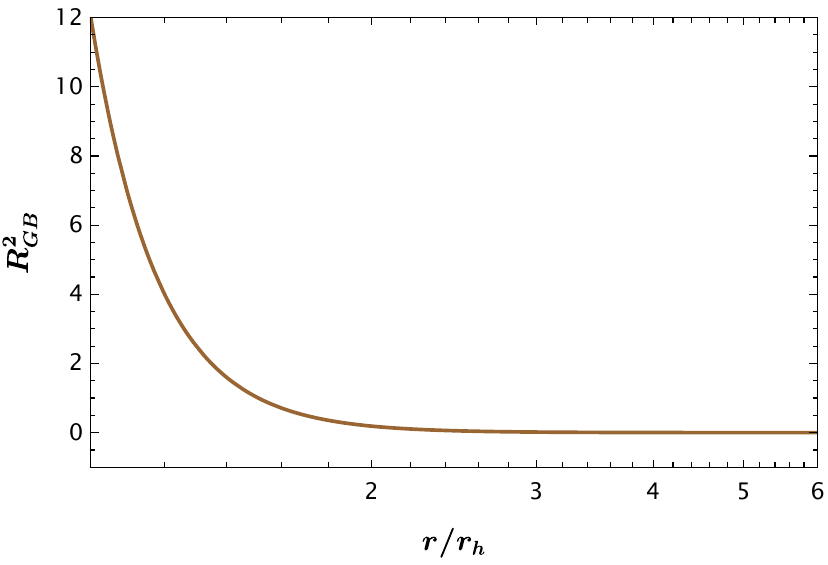}
    \caption{}
  \end{subfigure}
  \hfill
  \begin{subfigure}[b]{0.48\textwidth}
    \includegraphics[width=\linewidth]{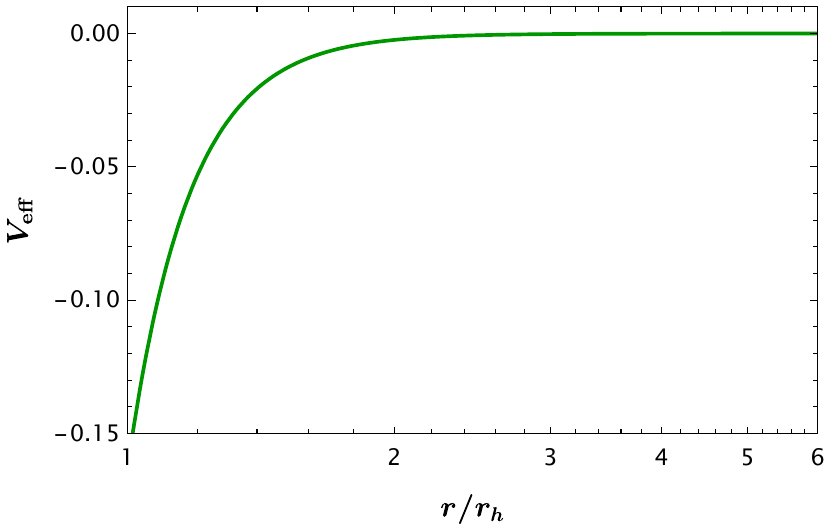}
    \caption{}
  \end{subfigure}
  \caption{(a) The quadratic GB term, for the indicative coupling function $f(\phi)=\alpha e^{\phi}$ and for $\lambda=-0.01$,
  $v=0.2$ and $\alpha=0.01$, and b) the effective potential $V_{\rm eff}=V- f(\phi) \mathcal{R}^2_{GB}$ of the scalar field
  for the same coupling function and parameter values.}
  \label{fig:GB_pseudo_flat}
  \end{figure}

\begin{figure}[t!]
  \centering
  \begin{subfigure}[b]{0.48\textwidth}
    \includegraphics[width=\linewidth]{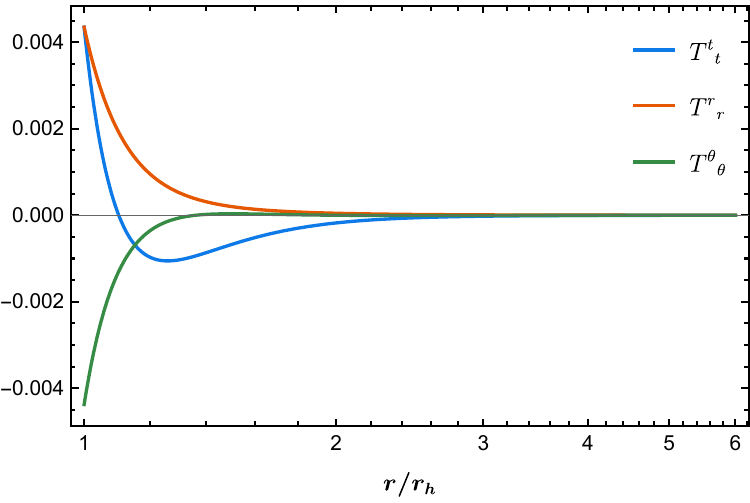}
    \caption{}
  \end{subfigure}
  \hfill
  \begin{subfigure}[b]{0.48\textwidth}
    \includegraphics[width=\linewidth]{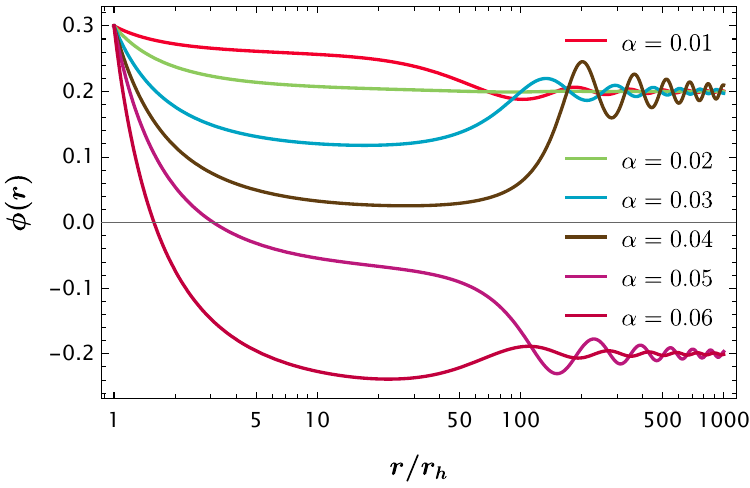}
    \caption{}
  \end{subfigure}
  \caption{(a) The components of the energy-momentum tensor in terms of $r$, for the indicative coupling function
  $f(\phi)=\alpha e^{\phi}$ and for $\lambda=-0.01$, $v=0.2$, $\phi_h=0.3$ and $\alpha=0.01$, and (b) the scalar field $\phi(r)$ for the same
  choice of $f(\phi)$, $\lambda$, $v$ and $\phi_h$ and different values of $\alpha$.}
  \label{fig:EMtensor_pseudo}
  \end{figure}

Is this departure from asymptotic flatness sourced by a remnant distribution of
energy far away from the black-hole horizon and accompanied by a non-vanishing curvature of spacetime?
In Fig.~\ref{fig:GB_pseudo_flat}(a), we present the quadratic
gravitational Gauss-Bonnet term which assumes a finite value at the horizon but rapidly decreases to zero with $r$.
The Gauss-Bonnet term is also part of the effective scalar potential, which is defined as 
$V_{\rm eff} \equiv V- f(\phi) \mathcal{R}^2_{GB}$ and displayed in Fig. \ref{fig:GB_pseudo_flat}(b): its finite
value at the black hole horizon gives its place to a vanishing value at infinity since both the bare
scalar potential and spacetime curvature reduce to zero at that regime \footnote{We note that a similar
behaviour for the scalar field and its potential was found in the analysis of \cite{Babichev:2022}, however, there, $\phi$
was demanded to reduce to its vev value at asymptotic infinity to enforce asymptotic flatness. Moreover, the GB term
and scalar potential were assumed to have the opposite signs from the ones adopted in our analysis, and, as a result,
the role of both terms were radically different.}.
To complete the picture, all independent components of the energy momentum tensor $T^\mu_\nu$ are presented
in Fig. \ref{fig:EMtensor_pseudo}(a): they remain finite at the black-hole horizon and quickly fall off at large distances. 
As a side comment, we may note that the energy density $\rho \equiv -T^t_t$
is negative near the black-hole horizon - a well known effect \cite{DBH} caused by the presence of the
gravitational Gauss-Bonnet term in the theory, that in fact facilitates the emergence of the scalarised black holes. 
We are thus led to a class of solutions with a regular horizon and a regular exterior geometry
over the entire radial range investigated. Although both the curvature
invariants and the components of the energy-momentum tensor fall off at large distances, the spacetime
fails to become asymptotically flat. The way in which the scalar field approaches its asymptotic value
seems therefore to play a decisive role in determining the asymptotic form of the gravitational background.
The physical implications of this unusual behaviour deserve further investigation.

Let us finally return to the parametric plot of 
Fig.~\ref{fig:Higgs_negative}(b). For a fixed value of $\phi_h$, we may move 
from the upper (pink) to the lower (blue) area by varying the coupling 
parameter $\alpha$. This is indeed depicted in Fig.~\ref{fig:EMtensor_pseudo}(b), 
where we present the form for the scalar field for the same coupling function 
$f(\phi)=\alpha e^\phi$ and different values of the
coupling parameter $\alpha$. We observe that, although 
all six solutions start from the same value $\phi_h=0.3$ at the black-hole 
horizon, they exhibit a significantly different behaviour as we move away 
from it. In particular, as the value of the coupling parameter $\alpha$ 
increases, the scalar field decreases at an increasingly higher rate close 
to the black-hole horizon, assuming progressively smaller values in the 
intermediate radial regime. For the four smaller values of $\alpha$, the 
scalar field eventually approaches the maximal point $\phi=+v$ whereas, 
for the two larger ones, it crosses the zero value and is subsequently 
drawn towards the alternative maximal point $\phi=-v$.
The value of the coupling parameter $\alpha$ of the scalar field to the GB 
term clearly determines the slope $\phi'_h$ of the scalar-field profile 
close to the black-hole horizon and, in conjunction with the value of 
$\phi_h$, forces the field to one of the two asymptotic vacua. 
It is very interesting that, although the two maximal 
points of the Higgs potential are completely degenerate, the non-minimal 
coupling of the scalar field to the GB term favours the selection of one 
of the two at large distances, through its action predominantly in the 
vicinity of the black-hole horizon.

 \begin{figure}[t!]
  \centering
   \begin{subfigure}[b]{0.48\textwidth}
    \includegraphics[width=\linewidth]{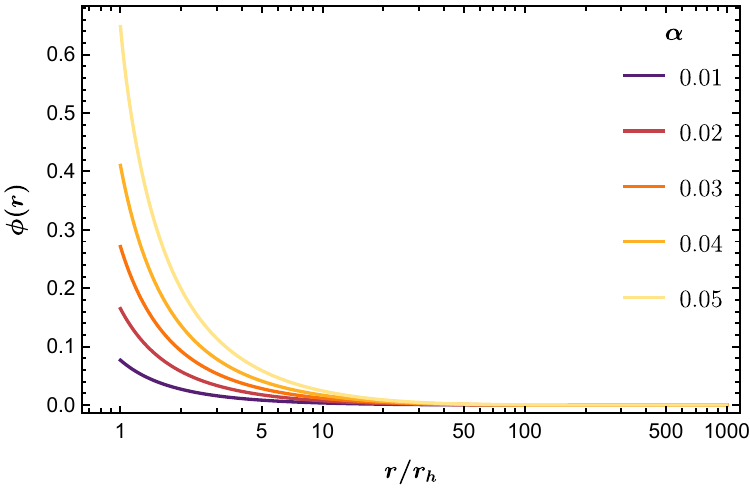}
    \caption{}
  \end{subfigure}
  \hfill
  \begin{subfigure}[b]{0.46\textwidth}
    \includegraphics[width=\linewidth]{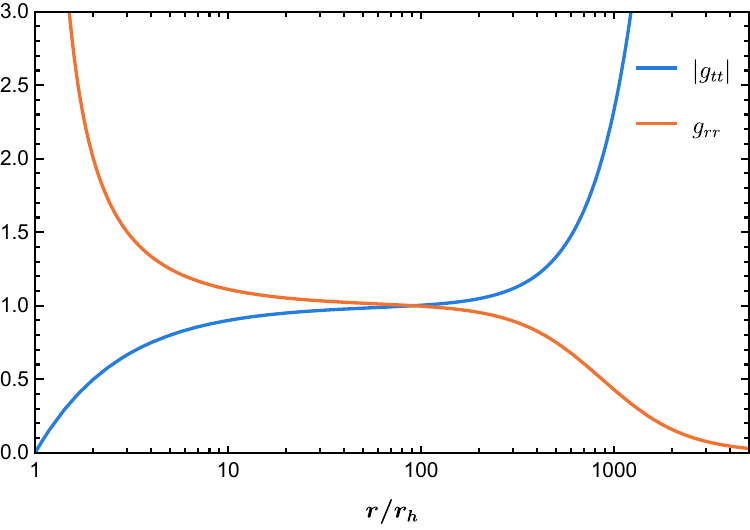}
    \caption{}
  \end{subfigure}
  \caption{(a) The scalar field $\phi(r)$ in terms of $r$, for a set of five asymptotically Anti de Sitter black-hole solutions
  emerging for the coupling function $f(\phi)=\alpha e^{\phi}$,  and (b) the corresponding
  $|g_{tt}|$ and $g_{rr}$ metric components.}
  \label{fig:scalar_AdS}
    \end{figure}

\subsection{Asymptotically Anti-de Sitter Black-Hole Solutions}\label{sec:ads}

The Higgs potential \eqref{eq:Higgs} possesses one more extremal point, the value $\phi=0$, which for $\lambda<0$
corresponds to its local minimum, as shown in Fig. \ref{fig:Higgs_negative}(a). Does a family of black-hole solutions 
exist where the scalar field approaches asymptotically the local minimum of the potential instead of the local maxima?
The answer is affirmative,  however, this family of solutions is much less extensive and significantly more difficult to
emerge compared to the family of black-hole solutions with oscillatory scalar tails presented in the previous subsection. These solutions
correspond to the black dotted-dashed line, that separates the pink and blue areas of black holes with oscillatory scalar tails, in the parametric plot of Fig.~\ref{fig:Higgs_negative}(b). The solutions depicted by this curve comprise a one-parameter family of black-hole solutions. 

In Fig. \ref{fig:scalar_AdS}(a), we present the profile of the scalar field for a set of black-hole solutions derived for the
indicative coupling function $f(\phi)=\alpha e^\phi$, for the parameter values $\lambda=-0.01$ and $v=0.2$ and
for five particular combinations of $(\phi_h, \alpha)$. All the presented solutions fall in the black dotted-dashed line
of Fig.  \ref{fig:Higgs_negative}(b) as one may easily check. Similar solutions have been found for many other choices of
the coupling function, but as they all exhibit the same profile they are not shown here. In all solutions, the scalar field
remains regular over the whole radial regime and approaches, at asymptotic infinity, a value extremely close to the local minimum of the potential at $\phi=0$, this time without oscillations. The scalar field adopts a constant value at asymptotic infinity, however, this value leads to a remnant potential energy $V_\infty=V(\phi_\infty)\simeq -|\lambda|v^4/4$. This is equivalent to a negative effective cosmological constant $\Lambda_{\rm eff}=V_\infty/2$, and, as a result, these black-hole solutions are expected to exhibit an asymptotically
Anti de Sitter behaviour. This is indeed depicted in Fig. \ref{fig:scalar_AdS}(b), where the solutions for the $|g_{tt}|$ and $g_{rr}$
metric  components are presented: their profile is characteristic of one possessing a black-hole horizon at small values of $r$ and
a form dominated by a negative cosmological constant at radial infinity where $|g_{tt}|\sim g_{rr}^{-1}\sim -\Lambda_{\rm eff}r^2/3$, after normalising the time coordinate. 

\begin{figure}[t!]
  \centering
  \begin{subfigure}[b]{0.47\textwidth}
    \includegraphics[width=\linewidth]{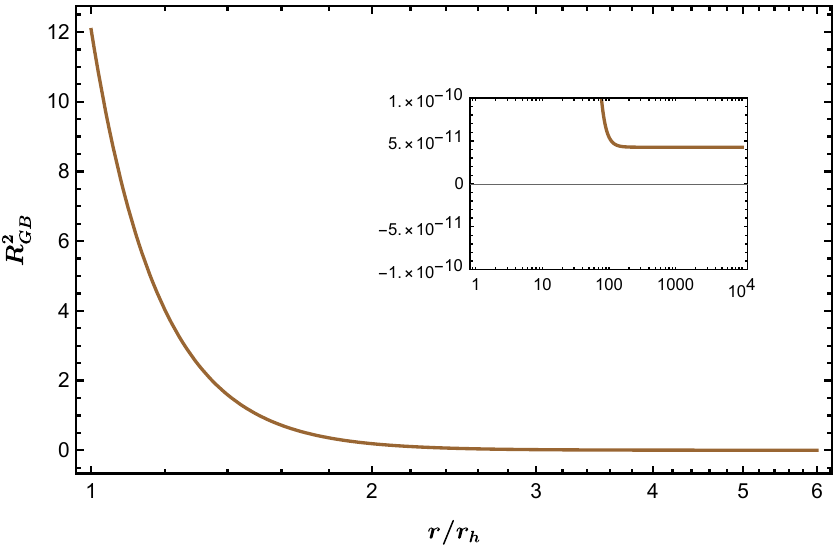}
    \caption{}
  \end{subfigure}
  \hfill
  \begin{subfigure}[b]{0.48\textwidth}
    \includegraphics[width=\linewidth]{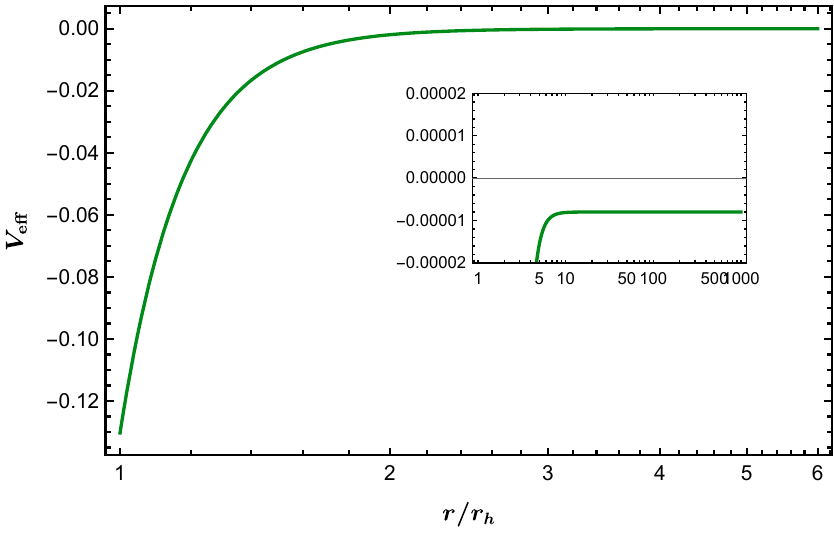}
    \caption{}
  \end{subfigure}
  \caption{(a) The GB term, and b) the effective potential $V_{\rm eff}$ for an indicative asymptotically AdS black hole
  derived for $f(\phi)=\alpha e^{\phi}$, $\lambda=-0.01$ and $v=0.2$.}
  \label{fig:GB_AdS}
  \end{figure}

It is of interest to determine in more detail both the asymptotic value adopted by the scalar field and the way in which it approaches this value. In contrast to the case studied in the previous subsection, the GB term now assumes a small but non-vanishing value at asymptotic infinity. Indeed, for an Anti de Sitter asymptotic geometry with $\Lambda_{\rm eff}=V_\infty/2<0$, it holds that $\mathcal{R}^2_{GB}\sim 8\Lambda_{\rm eff}^{2}/3$. Thus, the scalar-field equation \eqref{scalar-eq}, evaluated at asymptotic infinity, leads to the constraint
\beq
\dot V(\phi_\infty)=\frac{2}{3}\,\dot f(\phi_\infty)V^2(\phi_\infty)\,.
\label{eq:ads-vacuum}
\eeq
For $\dot f(0)\neq 0$, the limiting value of the scalar field is therefore slightly displaced from the minimum of the bare potential: for the small values of the coupling parameter employed here, we find to leading order that $\phi_\infty\simeq-\lambda v^6\dot f(0)/24$. Let us now consider a small deviation $\varphi(r)=\phi(r)-\phi_\infty$ of the scalar field from this value. The linearised field equations in the asymptotic regime admit a decaying homogeneous solution proportional to $r^{-n}$, where $n(n-3)=K$ and $K\simeq -3\ddot V(0)/\Lambda_{\rm eff}=24/v^2$ in the weak-coupling approximation. The growing homogeneous mode is excluded by the boundary condition at infinity. In addition, the mass-dependent part of the GB term gives rise to a particular solution proportional to $r^{-6}$. For the parameter values employed here, $K\simeq 600$ and thus $n>6$; as a result, when its coefficient is non-zero, it is the latter contribution that determines the leading fall-off,
\beq
\phi(r)-\phi_\infty\sim \frac{A}{r^6}\,.
\label{eq:ads-tail}
\eeq
If the GB source at this order vanishes, the decaying homogeneous mode may instead prevail. The above behaviour, together with the very small displacement of $\phi_\infty$ from zero, accounts for the non-oscillatory scalar-field profiles depicted in Fig.~\ref{fig:scalar_AdS}(a).

\begin{figure}[t!]
  \centering
  \begin{subfigure}[b]{0.47\textwidth}
    \includegraphics[width=\linewidth]{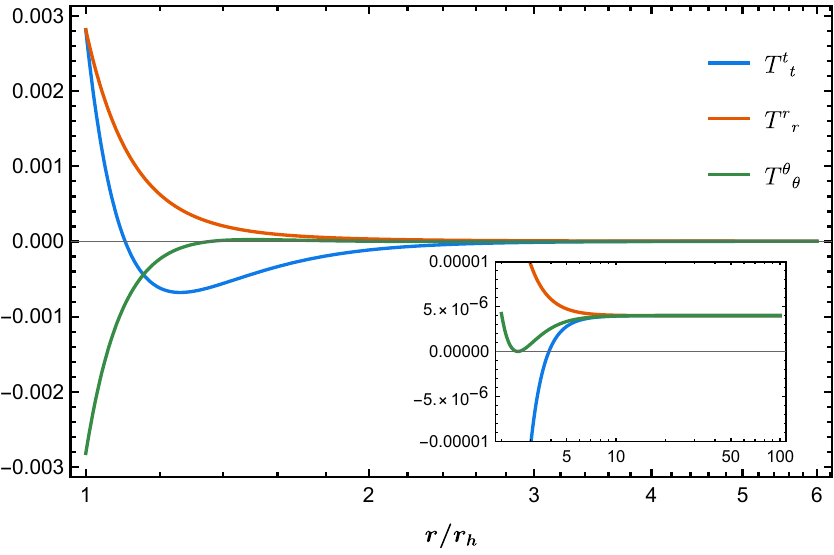}
    \caption{}
  \end{subfigure}
  \hfill
  \begin{subfigure}[b]{0.48\textwidth}
    \includegraphics[width=\linewidth]{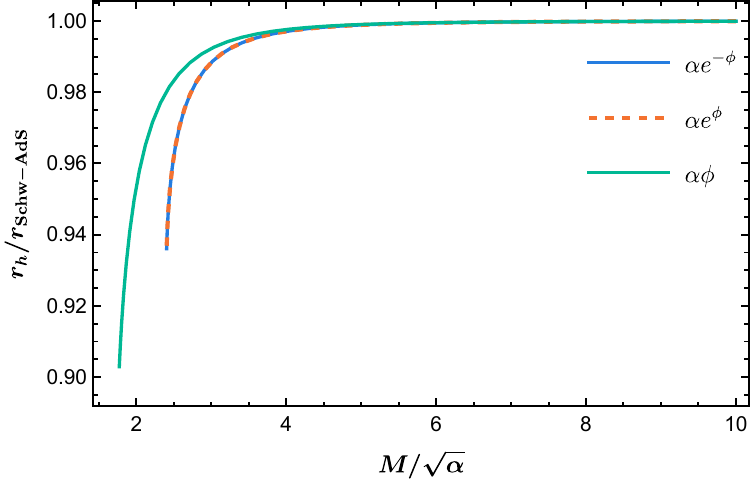}
    \caption{}
  \end{subfigure}
  \caption{(a) The components of the energy-momentum tensor, for an indicative asymptotically 
  AdS black hole derived for $f(\phi)=\alpha e^{\phi}$, and b) the normalised horizon radius $r_{h}/r_{Schw-AdS}$ of
  AdS black-hole solutions derived for three different coupling functions.}
  \label{fig:EMtensor_AdS}
  \end{figure}

The same conclusion about the structure of spacetime can be drawn from the profile of the GB term, presented in
Fig. \ref{fig:GB_AdS}(a). Note, that, being a quadratic quantity, the GB term cannot distinguish between a positive
and a negative cosmological constant; however, the presence of an asymptotic, albeit small, constant curvature of
spacetime is clear. The negative sign of the small, remnant effective potential is clearly seen in Fig.~\ref{fig:GB_AdS}(b), where we plot $V_{\rm eff}$ for this type of black-hole solutions. Note that the asymptotic contribution of the GB term to $V_{\rm eff}$ is small but non-vanishing. The
components of the energy momentum tensor $T^\mu_\nu$ present a profile identical to the one depicted in 
Fig. \ref{fig:EMtensor_pseudo}(a), however, the zoom-in plot of Fig.~\ref{fig:EMtensor_AdS}(a) reveals the small, non-vanishing asymptotic values of the energy density $\rho\equiv -T^t_t$ and of the pressure components $p_i\equiv T^i_i$, with $\rho=-p_i=V_\infty/2<0$.

Finally, in Fig. \ref{fig:EMtensor_AdS}(b), we present the value of the radius of the black-hole horizon, normalised with
respect to the corresponding value of the Schwarzschild-AdS solution, with the same value of the geometric mass parameter $M$, defined by $N(r)\simeq 1-\Lambda_{\rm eff}r^2/3-2M/r$, and the same asymptotic curvature. We
observe that this ratio remains always smaller than unity, therefore, the derived black-hole solutions are always smaller
in size than their corresponding GR analogues. For solutions with large values of the parameter $M/\sqrt{\alpha}$, their
horizon radius approaches the one of the Schwarzschild-AdS black hole for all forms of the coupling function of the theory.
However, for solutions with small values of $M/\sqrt{\alpha}$, the horizon radius of the GB black hole can be 
significantly smaller than the one of the GR solution.

\begin{figure}[t!]
  \centering
   \begin{subfigure}[b]{0.48\textwidth}
    \includegraphics[width=\linewidth]{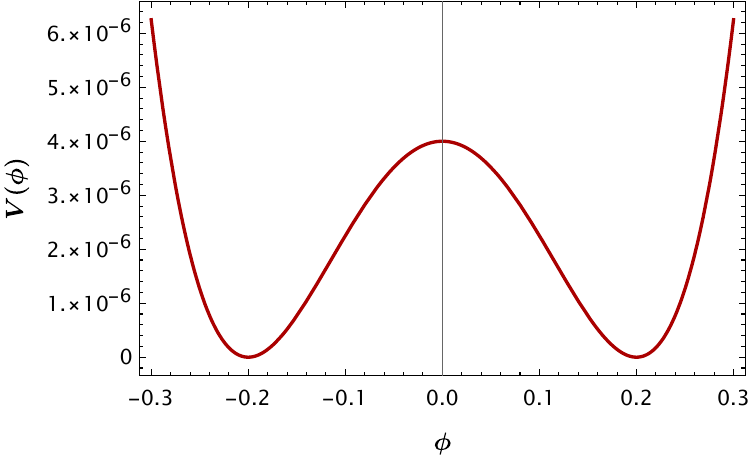}
    \caption{}
  \end{subfigure}
  \hfill
  \begin{subfigure}[b]{0.48\textwidth}
    \includegraphics[width=\linewidth]{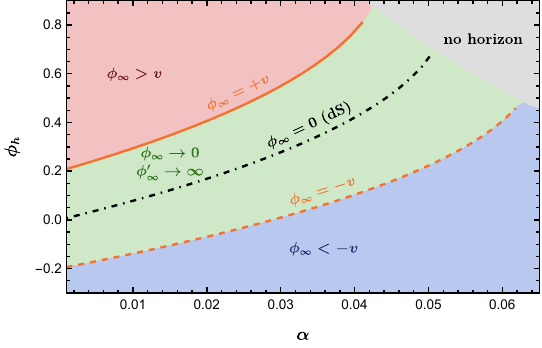}
    \caption{}
  \end{subfigure}
  \caption{(a) The Higgs potential $V(\phi)$ in terms of $\phi$, for $\lambda=0.01$ and $v=0.2$,  and (b) the
  corresponding parametric space $(\phi_h, \alpha)$ for the indicative coupling function $f(\phi)=\alpha e^\phi$.
  The middle (green) area describes solutions with a de Sitter-like exterior, with the black dotted-dashed curve denoting the regular de Sitter solutions; the upper (pink) and lower (blue) areas describe solutions for which $\phi$ evolves towards values larger than $+v$ and smaller than $-v$, respectively. The solid and dashed red curves denote asymptotically-flat black-hole solutions. In the upper-right (grey) area, the near-horizon conditions do not allow for a black-hole solution.}
  \label{fig:Higgs_positive}
    \end{figure}

\section{Black-hole Solutions for \texorpdfstring{$\lambda >0$}{lambda > 0}}\label{sec:positive}

We now turn to the study of the case where the potential parameter is positive, i.e. $\lambda>0$. The scalar potential
in this case assumes its ``normal'' form, which is depicted in Fig. \ref{fig:Higgs_positive}(a), for the indicative values $\lambda=0.01$
and $v=0.2$. We note that in this case the extremal point $\phi=0$ is a maximum whereas the points $\phi=\pm v$ correspond to
minima of the scalar potential. 

Also in this case, we considered a variety of forms for the
coupling function $f(\phi)$ and range of values for the parameters of the theory. The parametric space
$(\phi_h, \alpha)$ explored, for the theory with $\lambda>0$, is presented in Fig. \ref{fig:Higgs_positive}(b),
and includes a variety of black-hole solutions with different characteristics, classified by the asymptotic value of the
scalar field, as in the previous section. We present the different families of solutions in the following subsections.

\subsection{Asymptotically de Sitter Black-Hole Solutions}\label{sec:ds}

\begin{figure}[t!]
  \centering
   \begin{subfigure}[b]{0.48\textwidth}
    \includegraphics[width=\linewidth]{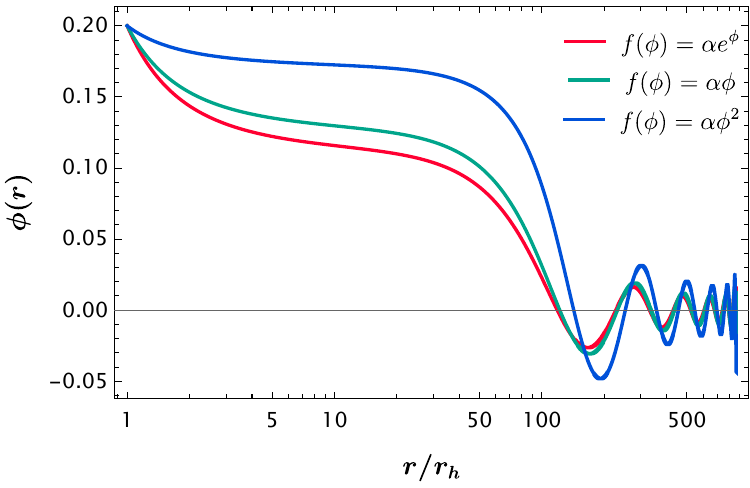}
    \caption{}
  \end{subfigure}
  \hfill
  \begin{subfigure}[b]{0.46\textwidth}
    \includegraphics[width=\linewidth]{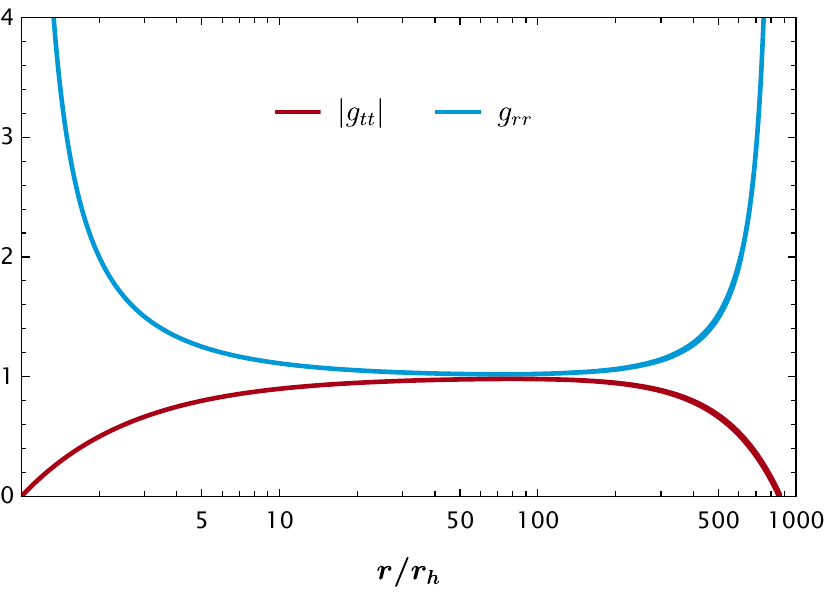}
    \caption{}
  \end{subfigure}
  \caption{(a) The solution for the scalar field $\phi(r)$ in terms of $r$, for different forms of the coupling function
  $f(\phi)$, for $\lambda=0.01$ and $v=0.2$,  and (b) the $|g_{tt}|$ and $g_{rr}$ metric components,
  for the indicative coupling function $f(\phi)=\alpha e^{\phi}$.}
  \label{fig:scalar_dS}
    \end{figure}

We first present the class of black holes in which the scalar field is drawn at large distances towards the vicinity of the maximal point of the scalar potential that, for $\lambda>0$, is located at $\phi=0$, as shown in Fig.~\ref{fig:Higgs_positive}(a). These
black-hole solutions correspond to the middle (green) area of the parametric plot of Fig.  \ref{fig:Higgs_positive}(b).
In Fig. \ref{fig:scalar_dS}(a), we present the solution for the scalar field for three indicative forms of the
coupling function, namely $f(\phi)=\alpha (e^{\phi}, \phi, \phi^2)$. The scalar field at large distances indeed oscillates around a value very close to the maximal value $\phi=0$ for every form of the coupling function shown. In that case, an approximately constant, positive potential energy $V\simeq\lambda v^4/4$ remains at large distances, acting as a positive effective cosmological constant $\Lambda_{\rm eff}\simeq\lambda v^4/8$ and giving rise to a de Sitter-like behaviour of the gravitational background.  
This is indeed depicted in Fig. \ref{fig:scalar_dS}(b), where the solutions for the $|g_{tt}|$ and $g_{rr}$ metric 
components are presented: moving away from the black-hole horizon $r_h$ and after passing through an 
intermediate approximately flat regime, a second horizon $r_c$ - a cosmological one this time - readily emerges. 

\begin{figure}[t!]
  \centering
  \begin{subfigure}[b]{0.48\textwidth}
    \includegraphics[width=\linewidth]{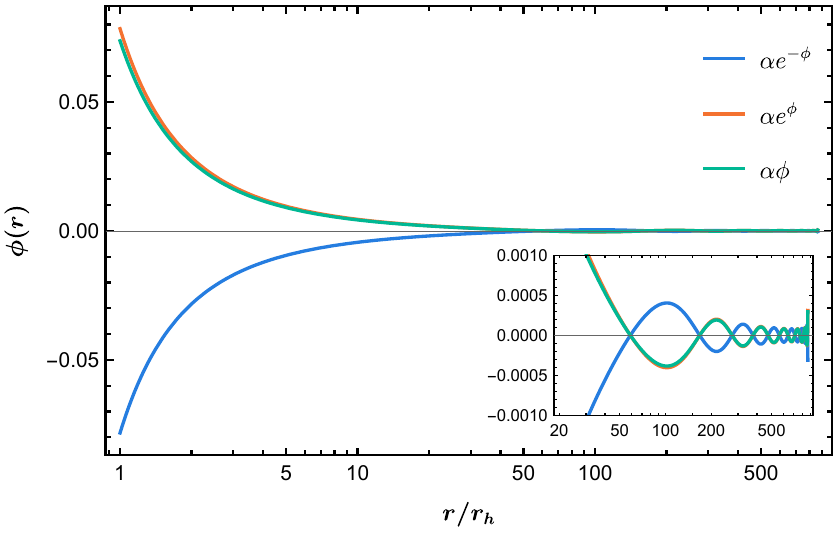}
    \caption{}
  \end{subfigure}
  \hfill
  \begin{subfigure}[b]{0.48\textwidth}
    \includegraphics[width=\linewidth]{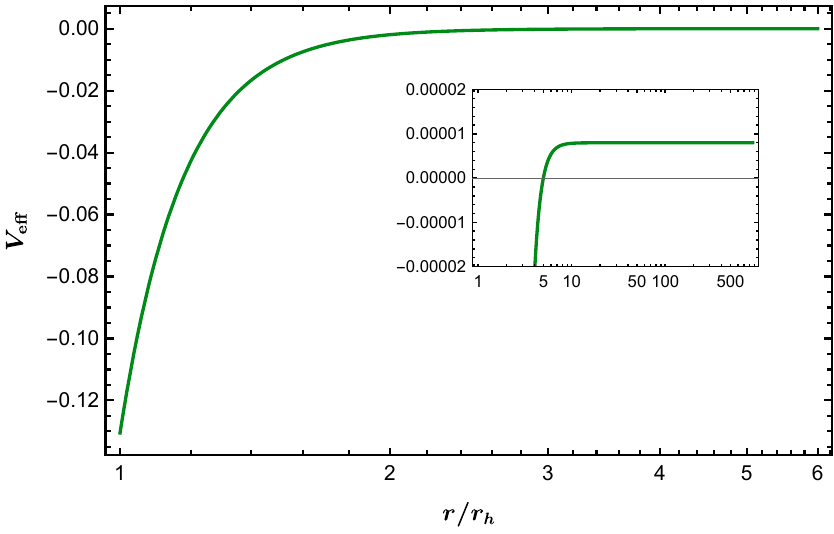}
    \caption{}
  \end{subfigure}
  \caption{(a) The profile of the scalar field for three robust asymptotically de Sitter black hole solutions, and b) the effective
  potential of the scalar field, for $f(\phi)=\alpha e^\phi$. } \label{fig:robust_dS}
  \end{figure}

However, not all of these asymptotically de Sitter solutions are well defined. Most of them, although they are regular near the
black-hole horizon, are characterized by a diverging $\phi'(r)$ near the cosmological horizon. A robust subclass of solutions,
with regular scalar field and geometrical background over the entire radial regime between the two horizons, is represented by the one-parameter family depicted by the black dotted-dashed curve in the middle of the green area in Fig.~\ref{fig:Higgs_positive}(b). 
We present three such indicative solutions, for $f(\phi)=\alpha (e^\phi, \phi, e^{-\phi})$, $\lambda=0.01$, $v=0.2$ and
$\alpha=0.01$, in Fig. \ref{fig:robust_dS}(a). For these solutions, the effective scalar potential $V_{\rm eff}$ is shown in
Fig. \ref{fig:robust_dS}(b), with the constant positive remnant energy being clearly visible. The GB term has a form
identical to the one presented in Fig. \ref{fig:GB_AdS}(a), and therefore is not shown here.

\begin{figure}[t!]
  \centering
  \begin{subfigure}[b]{0.48\textwidth}
    \includegraphics[width=\linewidth]{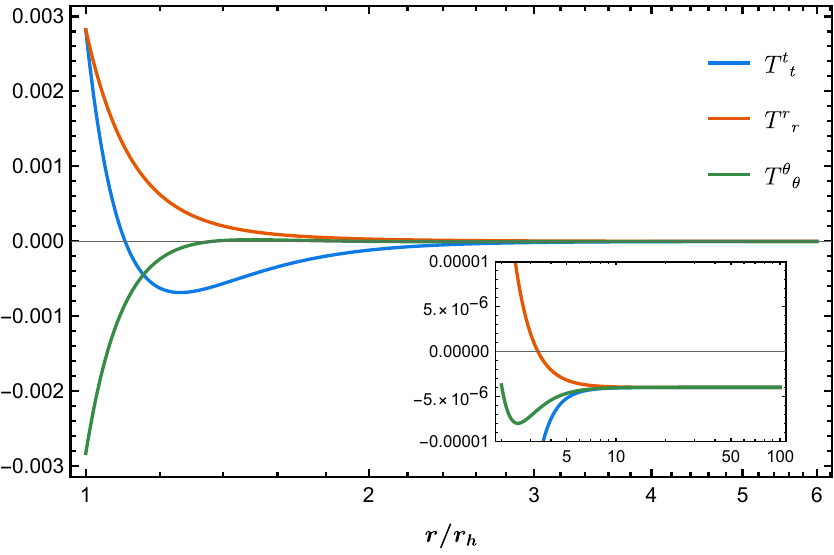}
    \caption{}
  \end{subfigure}
  \hfill
  \begin{subfigure}[b]{0.48\textwidth}
    \includegraphics[width=\linewidth]{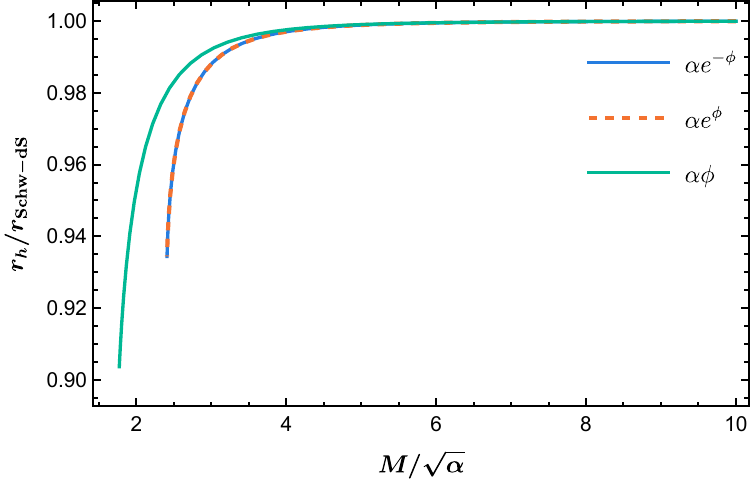}
    \caption{}
  \end{subfigure}
  \caption{(a) The components of the energy-momentum tensor with a zoomed-in inset, for an indicative robust asymptotically 
  dS black hole derived for $f(\phi)=\alpha e^{\phi}$, and b) the normalised horizon radius $r_{h}/r_{Schw-dS}$ of
  dS black-hole solutions derived for three different coupling functions.}
  \label{fig:EMtensor_dS}
  \end{figure}
  
In an attempt to justify the above behaviour of the scalar field, let us first focus on the approximately flat radial regime encountered between the two horizons. For small values of the scalar field, the bare potential satisfies $\ddot V(0)=-\lambda v^2<0$. Let $\phi_*$ denote the constant-field value associated with the de Sitter vacuum, determined by the same condition as in Eq.~\eqref{eq:ads-vacuum} and lying very close to zero for the values of the parameters employed here. In the intermediate regime, neglecting the small GB corrections and the departure of the metric from its flat form, the scalar-field equation linearised around $\phi_*$ admits the approximate solution
\beq
\phi(r)\simeq\phi_*+\frac{A}{r}\sin\bigl(v\sqrt{\lambda}\,r+\Theta\bigr)\,.
\label{eq:ds-osc}
\eeq
The oscillatory behaviour of the scalar field is thus similar to that encountered in Section~\ref{sec:oscillatory}, with the field being drawn towards the vicinity of a maximal point of its potential in both cases. In the present case, however, the existence of the cosmological horizon alters the behaviour of the field as we approach the end of the static radial regime, and the above approximation is no longer applicable there. For a regular, non-extremal cosmological horizon, demanding a finite value $\phi_c\equiv\phi(r_c)$ and employing Eq.~\eqref{scalar-eq} in the vicinity of $r_c$, we obtain
\beq
\phi(r)=\phi_c+\frac{\dot V(\phi_c)-\dot f(\phi_c)\,\mathcal{R}^2_{GB}\big|_{r_c}}
{N'(r_c)}\,(r-r_c)+\cdots\,.
\label{eq:ds-horizon}
\eeq
The value of $\phi_c$ need not coincide with $\phi_*$; it is the finiteness of the field and the regularity condition on its slope at the cosmological horizon that distinguish the solutions of Fig.~\ref{fig:robust_dS}(a) from the generic solutions depicted in Fig.~\ref{fig:scalar_dS}(a).

The profile of the components of the energy-momentum tensor, that include both the kinetic and potential energy, confirm
the regular character of the scalar field over the entire causal spacetime for the robust set of solutions we have found.
Figure \ref{fig:EMtensor_dS}(a) depicts also a zoomed-in plot of the three independent components of $T^\mu_\nu$ with the
characteristic behaviour anticipated for a vanishing kinetic energy and a constant, positive potential energy leading to
$\rho\equiv -T^t_t\simeq -T^i_i=-p_i>0$ in the distant part of the static region. 

For completeness, in Fig. \ref{fig:EMtensor_dS}(b), we finally present
the horizon value of the GB scalarised black holes we have found, normalised with respect to the horizon radius of the
Schwarzschild-de Sitter solution with the same mass. As in the case of the asymptotically Anti de Sitter solutions of the
previous section, all GB scalarised solutions are smaller in radius compared to their GR analogues with the black-hole
horizon radius approaching the corresponding GR prediction for large masses but decreasing with decreasing mass. 
We note that due to the presence of the cosmological horizon, the definition of mass requires an explicit prescription,
since the usual normalization of the timelike Killing vector at spatial infinity is unavailable. For the solutions considered
here, an approximately flat intermediate region does exist between the black-hole and
cosmological horizons, $r_h\ll r\ll r_c$, where the metric components $|g_{tt}|$ and $g_{rr}$ are close to unity. We fix
the normalization of the Killing vector proportional to $\partial_t$ at a reference radius within this region, 
and estimate the geometric mass parameter from the form $N(r)\simeq 1-2M/r-\Lambda_{\rm eff}r^2/3$ in this regime.  

\subsection{Asymptotically-Flat Black-Hole Solutions}\label{sec:af}

A class of black-hole solutions also emerges where the scalar field approaches at large distances the minimal points of the
scalar potential which, for $\lambda>0$, are located at $\phi=\pm v$, as shown in Fig. \ref{fig:Higgs_positive}(a). As in the
theory with $\lambda<0$, these solutions are much less extensive and more difficult to spontaneously emerge. They
comprise one-parameter families of solutions, and are described by the solid and dashed red lines located
at the boundaries of the green area in the parametric plot in Fig. \ref{fig:Higgs_positive}(b). 

\begin{figure}[t!]
  \centering
   \begin{subfigure}[b]{0.48\textwidth}
    \includegraphics[width=\linewidth]{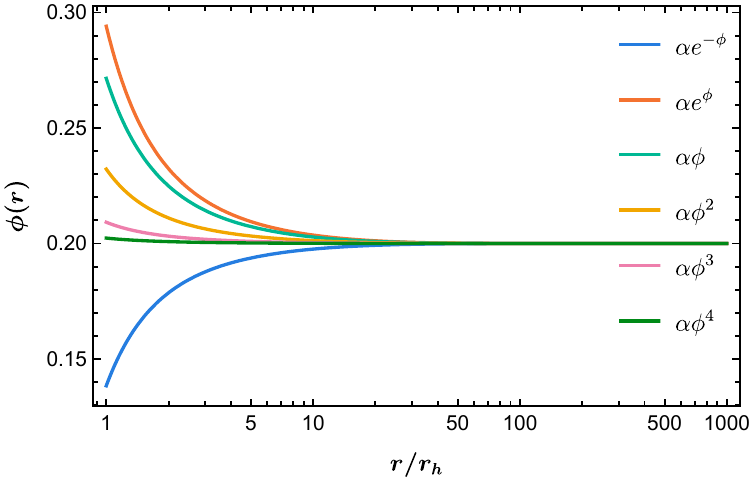}
    \caption{}
  \end{subfigure}
  \hfill
  \begin{subfigure}[b]{0.48\textwidth}
    \includegraphics[width=\linewidth]{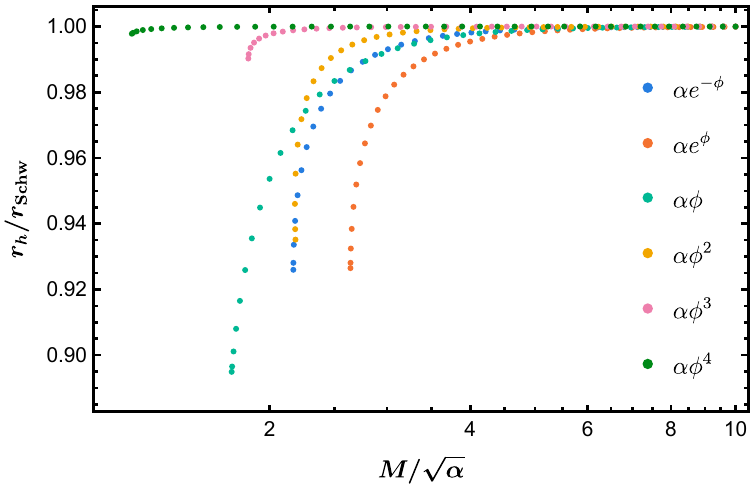}
    \caption{}
  \end{subfigure}
  \caption{(a) The solution for the scalar field $\phi(r)$ in terms of $r$, for different forms of the coupling function
  $f(\phi)$, for $\lambda=0.01$, $v=0.2$ and $\alpha=0.01$,  and (b) the normalised horizon radius $r_h/r_{\rm Schw}$ of asymptotically-flat black-hole solutions for different forms of the coupling function.}
  \label{fig:scalar_flat}
    \end{figure}

In Fig. \ref{fig:scalar_flat}(a), we present the solution for the scalar field for a variety of forms of the coupling function
$f(\phi)$, and for the indicative values $\lambda=0.01$, $v=0.2$ and $\alpha=0.01$. We observe that the scalar field
solution remains regular over the whole radial regime and approaches, for this set of values of $\phi_h$, the local
minimal value $\phi=+v$ at asymptotic infinity (solid red line). A second family of solutions emerges where the scalar
field approaches the alternative minimum $\phi_\infty=-v$ (red dashed line) once the proper values of $\phi_h$ have
been chosen.

The fact that the scalar field approaches either of the two minimal points of the potential without undergoing oscillations may be easily understood if we consider the scalar-field equation \eqref{scalar-eq} at large distances from the black-hole horizon. Setting again $\phi(r)=\phi_\infty+\varphi(r)$, with $\phi_\infty=\pm v$, we now find that $\mu^2\equiv\ddot V(\phi_\infty)=2\lambda v^2>0$. In the asymptotically-flat regime, where $N(r)\simeq 1-2M/r$, the homogeneous part of the linearised scalar-field equation therefore admits exponentially growing and decaying solutions, with the former excluded by the boundary condition at infinity. However, the GB term, although small in this regime, provides a source term for the scalar field since $\mathcal{R}^2_{GB}\sim 48M^2/r^6$. Balancing this contribution against $\ddot V(\phi_\infty)\varphi$, we readily obtain the leading asymptotic form
\beq
\phi(r)\simeq\phi_\infty+\frac{48M^2\dot f(\phi_\infty)}{\mu^2 r^6}\,.
\label{eq:af-tail}
\eeq
For a non-vanishing coefficient of the GB source, the above term dominates over the exponentially decaying homogeneous solution at sufficiently large distances; in the absence of this source the latter may instead determine the asymptotic behaviour. It is interesting to compare the above profile with the one derived in Section~\ref{sec:oscillatory}: although in both cases the scalar field is found to approach the same values $\phi_\infty=\pm v$, the change in sign of the parameter $\lambda$ leads to a radically different way in which these values are approached. The present fall-off is sufficiently fast to allow both $m(r)$ and $\delta(r)$ to assume finite limiting values, in agreement with the asymptotically-flat form of the gravitational background.

As the scalar field acquires one of its constant vev values far away from the black-hole horizon, no kinetic or potential
energy is again left for the scalar field. The quadratic Gauss-Bonnet term and the effective scalar potential also fall off at large distances and exhibit profiles similar to those for the solutions with oscillatory scalar tails derived in the theory with $\lambda<0$ and shown in Fig.~\ref{fig:GB_pseudo_flat}(a,b). The components of the energy-momentum tensor
$T^\mu_\nu$ in this case have the same form as the ones presented in Fig. \ref{fig:EMtensor_pseudo}(a) and therefore
we refrain from repeating them here. 

Figure \ref{fig:scalar_flat}(b) finally presents the horizon value of this type of class of asymptotically-flat, scalarised black
holes.  Again, the horizon radius is normalised with respect to the horizon radius of the Schwarzschild solution with the
same mass. The profile of this quantity follows the behaviour depicted by all the other one-parameter families of
solutions found: all GB scalarised solutions are smaller in radius compared to their GR analogues.  The black-hole
horizon radius approaches the corresponding GR prediction for large masses while it decreases as the mass decreases,
too. For polynomial forms of the coupling function, as the power of $\phi$ increases the horizon radius stays very close
to the horizon radius of the GR solution, while, for small powers of $\phi$, the reduction in the size of the GB solutions
becomes significant.

\subsection{Black-Hole Solutions with an Undetermined Asymptotic Form}\label{sec:undetermined}

Let us finally briefly comment on the nature of the black-hole solutions corresponding to the upper (pink) and lower
(blue) areas of the parametric plot of Fig. \ref{fig:Higgs_positive}(b). Whereas, in the middle (green) area of the parametric
space $(\phi_h, \alpha)$, the scalar field oscillates around a value close to the maximal point $\phi=0$ and, in the solid and dashed
red lines, it adopts the minimal values $\phi_\infty=+v$ and $\phi_\infty=-v$, respectively, in the upper and lower areas
the field does not reduce to a specific asymptotic value. Instead, in the upper (pink) area, $\phi$ moves asymptotically to
values  much larger than $+v$, and in the lower (blue) area, to values much smaller than $-v$. Preliminary numerical calculations indicate the formation of an outer horizon, with the scalar field approaching a finite, albeit as yet undetermined, value. However, the scalar field and metric functions do not appear to follow the usual de Sitter behaviour. A detailed investigation of the regularity of this horizon and of the nature and physical properties of these solutions is left for a future work.

\section{Existence criteria and Emergence of Solutions}\label{sec:criteria}

In the previous two sections, we have studied two different scalar-tensor theories, with the same form of the scalar potential
but with a different sign of the coupling parameter $\lambda$. In the context of each theory, we have presented distinct
classes of solutions characterised by a different asymptotic form of the spacetime geometry.  In each case, this asymptotic form
was linked to the value that the scalar field assumed far away from the black-hole horizon, and determined the presence,
or not, of a remnant distribution of energy in that spacetime regime. We have also demonstrated that these classes
of solutions cover different parts of the parametric space of the theory, and are thus more or less likely to spontaneously emerge by solving
an initial value problem, i.e. starting from the horizon and allowing the solution to freely evolve outwards. Some of these classes
were found to prevail in the parametric space, while others arise by carefully selecting the values of the $(\phi_h, \alpha)$ 
parameters.
In this section, we  attempt to justify  the likelihood of the emergence of these different classes of solutions,
and to shed light to the interplay between the scalar-field characteristics and the asymptotic form of spacetime.

To this end, we will employ the old no-hair theorem (see also \cite{DorlisNoHair2023,BallesterosOrtin2024}) and the scalar field equation \eqref{scalar-eq} which can be rewritten as 
\beq
\nabla^2 \phi - \dot V_{\rm eff}=0\,, \label{eq:scalar-new}
\eeq
in terms of the effective potential $V_{\rm eff}=V(\phi)-f(\phi)\,\mathcal{R}^{2}_{GB}$ for the scalar field. Here, a dot over $V_{\rm eff}$ denotes a derivative with respect to $\phi$ at fixed curvature, i.e. $\dot V_{\rm eff}=\dot V-\dot f\mathcal{R}^2_{GB}$. Starting from the most usual form of the old no-hair theorem, we multiply the above equation by $f(\phi)$ and integrate over the static exterior region. Factoring out the common time and angular integrations, we readily obtain
\beq
\int_{r_h}^{r_{far}} dr\, e^{-\delta(r)}r^2 f(\phi) \left(\nabla^2\phi-\dot V_{\rm eff}\right)=0\,
\eeq
and after integrating by parts the first term inside the brackets, we find
\beq
\left[e^{-\delta(r)}r^2 f(\phi)N\phi'\right]_{r_h}^{r_{far}}-\int_{r_h}^{r_{far}}dr\,e^{-\delta(r)}r^2\,\Bigl[\dot f(\phi)\partial_\mu\phi\,\partial^\mu\phi+ f(\phi)\dot V_{\rm eff}\Bigr]=0\,.
\label{constraint-1}
\eeq
As a reminder, we note that the dot over functions of $\phi$ denotes the derivative with respect to the scalar field.
In the above, we have used the fact that $\phi=\phi(r)$ and thus the surface integral reduces to the evaluation of the quantity
$e^{-\delta(r)}r^2 f(\phi)\partial^r\phi$ at the limits of the static radial regime $[r_h,r_{far}]$. For the solutions with no outer radial boundary, the limit $r_{far}\to+\infty$ will be taken whenever the corresponding terms admit such a limit, whereas for the regular de Sitter solutions $r_{far}=r_c$.
We may easily find, employing the asymptotic behaviour of the metric functions and scalar field \eqref{expansion}, that this
combination vanishes as ${\cal O}(r-r_h)$ at the black-hole horizon. The surface term also vanishes at a regular cosmological horizon and for the AF and AdS fall-offs discussed above. In the case of the oscillatory solutions of Section~\ref{sec:oscillatory}, however, the vanishing of the surface term at infinity cannot be assumed and the constraint should be considered at a finite outer radius. The radial dependence of $\phi$ also leads to the result:  
$\partial_\mu \phi\,\partial^\mu \phi = N(r) \phi'^2\geq 0$. Then, the constraint \eqref{constraint-1} takes the form
\beq
\left[e^{-\delta(r)}r^2 f(\phi)N\phi'\right]_{r_{far}}-\int_{r_h}^{r_{far}}dr\,e^{-\delta(r)}r^2\,\Bigl[\dot f(\phi)N\phi'^2+f(\phi)(\dot V-\dot f\mathcal{R}^{2}_{GB})\Bigr]=0.
\label{constraint-2}
\eeq
Leaving aside, for the moment, the first term, we observe that for $V(\phi)=0$, if $\dot f$ is of definite sign throughout the exterior region, the above constraint requires $f(\phi)>0$ somewhere in that region for a solution with a non-trivial scalar field to emerge, provided that the GB term is non-negative throughout the exterior region, as suggested by the profiles of Figs.~\ref{fig:GB_pseudo_flat}(a) and \ref{fig:GB_AdS}(a). This constraint was obtained in \cite{ABK} where multiple families
of asymptotically-flat black-hole solutions were accordingly found.  As it was shown later \cite{Papageorgiou}, the presence
of the surface term at infinity leads to a partial relaxation of the integral constraint and may allow for the emergence of
scalarised solutions in parts of the parameter space where the coupling function $f(\phi)$ is also negative. 
Focusing now to the role of the scalar potential, and assuming that $f(\phi)>0$, as this covers the largest part of the black-hole
solutions in the theory, we observe from \eqref{constraint-2} that, where $\dot f\ne 0$, for $\dot V/\dot f<0$, the potential term would {\it enhance}
the helping effect of the GB term on the emergence of scalarised solutions, while for $\dot V/\dot f>0$, the potential would
{\it resist} the action of the GB term. %
The aforementioned synergetic action between $\dot V$ and $\dot f$ in the emergence of the solutions can be seen in the results found in the previous Sections. For several of the derived solutions, the two derivatives have opposite signs over an extensive part of the radial regime, without of course excluding exceptions from this behaviour, as for example the solution with oscillatory scalar tails for $f(\phi)=\alpha e^{-\phi}$ in the theory with $\lambda<0$. Moreover, the sign of their ratio may change when oscillations of the scalar field take place.

The roles played by the GB term and the scalar potential in the emergence of scalarised black-hole solutions can also be seen
by another variant of the old no-hair theorem: multiplying  \eqref{eq:scalar-new} by $V_{\rm eff}$, integrating over spacetime and
performing the same integration by parts of the first term, we obtain
\beq
\left[e^{-\delta(r)}r^2 V_{\rm eff}N\phi'\right]_{r_{far}}-\int_{r_h}^{r_{far}}dr\,e^{-\delta(r)}r^2\,\left\{\dot V_{\rm eff}\Bigl[N\phi'^2+V_{\rm eff}\Bigr]-Nf\phi'\partial_r\mathcal{R}^2_{GB}\right\}=0.
\label{constraint-3}
\eeq
Focusing first on the main integral constraint, we observe that the last term inside the integral involves the combination $\phi'\partial_r\mathcal{R}^2_{GB}$. Although this term may be important in the near-horizon and intermediate radial regimes, it becomes small at large distances for the majority of solutions presented in this work, where the scalar field approaches a constant value and the variation of the curvature of spacetime is small. If the contribution of this term and of the surface term is subdominant, a negative value of $V_{\rm eff}=V-f\mathcal{R}^2_{GB}$ may help to counterbalance the kinetic term in the integrand; the sign of $\dot V_{\rm eff}$ must of course also be taken into account. Close to the black-hole horizon, $V_{\rm eff}$ is often dominated by the GB term and, for $f>0$, this quantity is indeed negative, as Figs.~\ref{fig:GB_pseudo_flat}(b), \ref{fig:GB_AdS}(b) and \ref{fig:robust_dS}(b) depict. As we move, however, to large distances, the GB contribution to $V_{\rm eff}$ decreases and the scalar field approaches a value for which $\dot V_{\rm eff}$ becomes very small. These features may facilitate the satisfaction of the integral constraint, but its validity depends on the entire radial profile.

The question which emerges next is which extremal point of the potential is more likely to be chosen by the scalar field
as its asymptotic value at large distances when the initial value problem is solved. In both versions of the theory
studied in this work, with $\lambda<0$ and $\lambda>0$, the classes of solutions that cover the largest parts of the parametric
spaces had the scalar field adopting a value that always corresponds to a local {\it maximum} of the potential. In an attempt to justify
this behaviour, we now multiply \eqref{eq:scalar-new} by $dV_{\rm eff}/d\phi$, and working as before we find the constraint
\beq
\left[e^{-\delta(r)}r^2\dot V_{\rm eff}N\phi'\right]_{r_{far}}-\int_{r_h}^{r_{far}}dr\,e^{-\delta(r)}r^2\,\Bigl[\ddot V_{\rm eff}N\phi'^2+\dot V_{\rm eff}^{\,2}-N\dot f\phi'\partial_r\mathcal{R}^2_{GB}\Bigr]=0.
\label{constraint-4}
\eeq
Following the same line of thinking as before, we may argue that the last term inside the integral becomes small at large distances, although its contribution to the integral need not be negligible. If this contribution and the surface term can be neglected, the non-negative term $\dot V_{\rm eff}^{\,2}$ may be counterbalanced by the first term only in regions where $\ddot V_{\rm eff}<0$. Close to the black-hole horizon, the GB term may play an important role in this respect, while at large distances the concavity of the effective potential is, for small GB corrections, determined predominantly by that of the bare potential $V$. This argument points to a tendency for the scalar field to be drawn towards the vicinity of a local maximum of its potential. Such a tendency is indeed observed when solving the initial value problem for the oscillatory solutions of Section~\ref{sec:oscillatory} and the de Sitter-like solutions of Section~\ref{sec:ds}. As we have seen, the emergence of a regular de Sitter solution requires an additional condition at the cosmological horizon. The above arguments offer a qualitative interpretation of our numerical findings, including the need to select the horizon parameters carefully in order to obtain the families of solutions with prescribed regularity or asymptotic conditions; they do not constitute a sufficient existence criterion.

\begin{figure}[t!]
    \centering
     \includegraphics[width=0.48\textwidth, height=7cm]{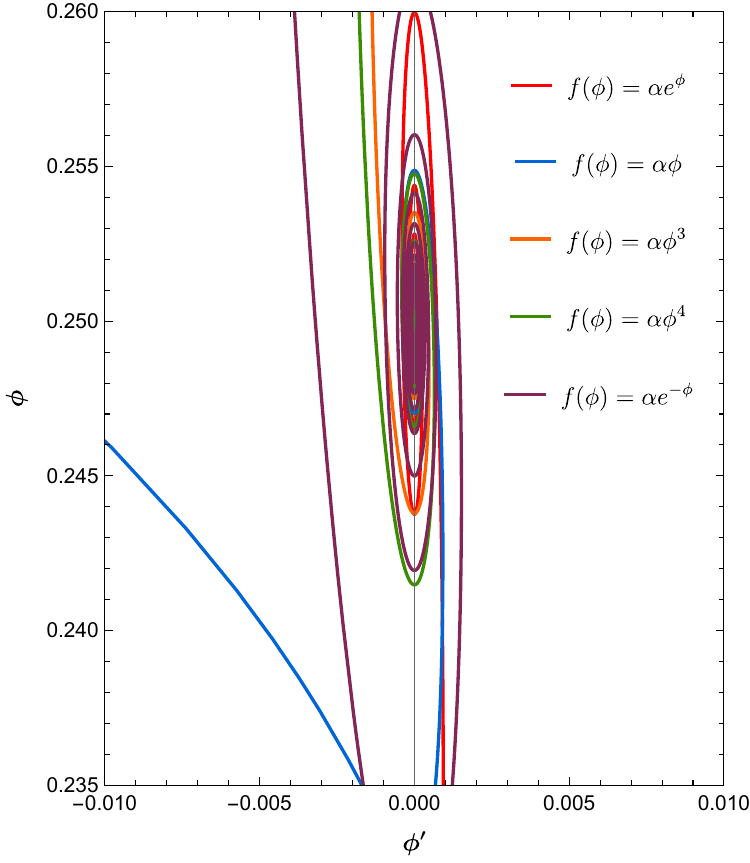}
    \caption{The attractor behaviour of the field $\phi$ towards its local maximum point at large distances, for $\lambda=-0.01$,
    $v=0.25$ and different forms of the coupling function $f(\phi)$.}
    \label{attractor}
\end{figure}

The adoption of the local maximum value of the potential by the scalar field at large distances is realised for a large
range of initial values of the parameter $\phi_h$, and this justifies also the broad extension of these families of black holes
in the parametric space of the theory. The aforementioned adoption is observed for a variety of forms of the coupling function $f(\phi)$ to the GB term. In Fig.~\ref{attractor}, we present a ($\phi$ vs. $\phi'$) plot, for indicative solutions with oscillatory scalar tails arising in the theory with $\lambda<0$, depicting the evolution of the field towards the maximal value $\phi=+v$ for the chosen horizon parameters and forms of the coupling function. A similar radial attractor behaviour is observed for the de Sitter-like solutions arising in the theory with $\lambda>0$. We stress that this behaviour refers to the radial evolution of the static solutions and does not imply their stability under time-dependent perturbations.  

\section{Conclusions}\label{sec:conclusions}

In this work, we have studied a family of scalar-tensor theories that include a scalar field $\phi$ coupled to the 
higher-curvature, quadratic Gauss-Bonnet term $\mathcal{R}^2_{GB}$ through a general coupling function 
$f(\phi)$. The theory was also supplemented by a self-interacting potential $V(\phi)$ that was chosen to have
the form of a Higgs-like potential. This selection was motivated not only by the fundamental role that this
potential plays in particle physics - a role that may not have been fully investigated in conjunction to gravity -
but also by its form which exhibits multiple extremal points, a feature that was found to be of fundamental importance
in our analysis for the emergence of black-hole solutions with specific characteristics.

The goal of this work was to derive new, spherically-symmetric black-hole solutions by building on previous analyses
where we had supplemented the Einstein-scalar-GB theory with either a cosmological constant \cite{BAK} or specific 
forms of scalar potential \cite{BKP2}. In the latter case, all forms of the potential, for which asymptotically-flat black-hole
solutions were found, shared some common characteristics, namely a negative coupling constant and the existence of
a single extremal point at the value $\phi=0$. In this work, we focused on the Higgs-like potential but considered both
signs of the coupling constant $\lambda$ in order to explore all possibilities regarding this fundamental form of
self-interaction potential. 

A number of different forms were also considered for the coupling function of the scalar field to the GB term. We restricted our study to positive values of the coupling parameter $\alpha$, as motivated by the sign of the curvature correction in the low-energy superstring theory. For the coupling functions employed, $f(\phi)$ is positive for $\phi>0$, although odd polynomial couplings may change sign when the field assumes negative values. Throughout our analysis the scalar field retains its canonical kinetic term.

The system of differential equations for the form of the metric functions and scalar field was solved numerically by integrating outwards from the black-hole horizon. By first solving an initial value problem, without imposing any particular asymptotic behaviour on the unknown functions, we were able to identify the distinct types of solutions that naturally emerge in different areas of the parametric space $(\phi_h,\alpha)$ of the theory. We subsequently employed a shooting procedure to determine the families of black holes satisfying the appropriate boundary conditions at radial infinity, or the conditions of regularity at the cosmological horizon in the case of the de Sitter solutions. In this way, the interplay between the form of the scalar potential and the emergence of the different classes of black-hole solutions was investigated. 

For $\lambda<0$, an extensive family of black-hole solutions was found first with the scalar field adopting
its local maximum points at $\phi=\pm v$ at infinity; this led naturally to a vanishing effective potential, energy-momentum tensor
and curvature of spacetime. However, the geometrical background did not assume at large distances the usual asymptotically-flat
form. Whereas the $g_{rr}$ component reduced to unity as anticipated, the $g_{tt}$ exhibited a slow departure from
this value and the mass function an oscillatory profile. This behaviour was the remnant of the oscillatory scalar tail, 
i.e. the way that the scalar field reduced to either of the two maximal values of the potential.
This family of solutions dominated the explored parametric space and emerged for a broad range of the initial values of the free parameters. A second family of black holes was also determined in which the scalar field reduced, at large
distances, to the third extremal point of its potential, the local minimum value $\phi=0$, up to a small displacement due to the non-vanishing asymptotic GB term. In this case, the negative
potential-energy remnant acted as a negative cosmological constant and supported solutions with an asymptotically-Anti
de Sitter profile. These particular solutions emerged for special combinations of the $(\phi_h, \alpha)$ parameters,
and comprised a one-parameter family of black-holes represented by a curve in the solution space placed between
the areas with $\phi_\infty=\pm v$.

For $\lambda>0$, the most extensive family of black-hole solutions emerged when the scalar field adopted
again, at large distances, the vicinity of the local maximal point of its potential, now located at $\phi=0$. This leaves a remnant potential
energy, in the form of a small positive cosmological constant, that supports a de Sitter asymptotic regime for the
gravitational background and the formation of a second, cosmological horizon. 
This class of solutions occupies the central part of the solution space of the theory and arises again
for a large range of initial parameter values. However, not all of these solutions were found to be robust as most
were characterized by a diverging $\phi'$ on the cosmological horizon. A one-parameter family of solutions located
at the center of this extensive area of asymptotically-de Sitter solutions were identified as black holes with a regular exterior.
On both sides of this central area, lie two curves that represent black-hole solutions emerging when the scalar field
adopts at large distances the local minimal values at $\phi=\pm v$. In this limit, the effective potential vanishes again and the
curvature is also zero. However, the effective mass of the scalar field is now positive, and thus no oscillations appear in
its profile. In consequence, the geometrical background assumes its usual asymptotically-flat limit; nevertheless, only
particular combinations of  the $(\phi_h, \alpha)$ parameters lead to their emergence. Beyond the curves of these
one-parameter families of solutions, two more extensive areas open up, where the field moves beyond $+v$ and $-v$, respectively, without approaching a known asymptotic vacuum.
Preliminary numerical calculations indicate the formation of a second horizon in these areas; however, the field and metric functions do not appear to admit the usual de Sitter expansions, and the regularity of this horizon remains to be investigated.

The four distinct, robust classes of black-hole solutions presented in this work are associated with the extrema of the scalar potential. When the extremal point was a local maximum, a broad range of initial values of the free parameters of the theory led to oscillations of the scalar field about that maximum. In the de Sitter case, an additional regularity condition selected the admissible solutions from this broader set. Conversely, when the extremal point was a local minimum, the solutions with the desired asymptotic behaviour belonged to one-parameter families represented by curves in the explored parametric space. In order to examine the different probabilities
for the emergence of these solutions, we formed three constraints, variants of the old no-hair theorem. The study of
these constraints revealed: (i) the condition for the synergetic role of the self-interaction potential and coupling function for the emergence
of scalarised black holes, and (ii) a qualitative explanation for the tendency of the scalar field to approach a local maximum of the effective potential in the radial evolution. The same arguments help to interpret the scalarised solutions obtained in \cite{BKP2} for a negative-definite polynomial potential and in \cite{Chew-Lim} for an inverted Higgs potential, without constituting sufficient existence conditions.

These four families of black holes, presented here in detail, were found to be free of irregular points within the exterior radial regime investigated. This was reflected in the profile of the quadratic gravitational GB term, the scalar
effective potential and all components of the energy-momentum tensor. For the regular asymptotically-flat, Anti de Sitter and de Sitter families, we also studied the ratio of the horizon radius to that of the corresponding GR analogue, using the mass prescriptions described in each case. The GB solutions examined were smaller in size than the corresponding GR solutions. That was anticipated given the repulsive 
nature of the GB term, when interpreted as an additional energy-density term: it facilitates the emergence
of a non-trivial scalar field but forces gravity to work harder in order to create the black-hole solution itself.

As a side result, our analysis revealed the interesting role that the GB term can play in the breaking of the
symmetry between the two degenerate vacuum expectation values at $\phi=\pm v$ via its coupling to the
scalar field. Depending on the value of the field $\phi_h$ at the black-hole horizon and that of the coupling parameter
$\alpha$, which determines the initial slope of the scalar field curve, the GB term can ``push'' the scalar field
to choose at large distances a particular value, either $\phi=+v$ or $\phi=-v$, that characterises the limiting scalar-field configuration, although the two signs of $\lambda$ lead to distinctly different asymptotic geometries. 

As the focal point of our present analysis was to investigate the different classes of black-hole solutions that
arise in conjunction with the asymptotic behaviour of the scalar field, as dictated by its self-interaction potential,
we leave for a future work a more detailed study of these solutions such as their thermodynamical properties, 
stability behaviour and observable effects via the study of particle trajectories in their neighbourhood (see, e.g.~\cite{BlazquezHierarchy2026,KhooQNM2025,BlazquezQNM2025} for recent investigations of the perturbative properties of EsGB black holes). Also, it
would be interesting to check the validity of the derived constraints in the case of additional forms of
self-interacting potentials, that are nevertheless robustly motivated by particle physics models,
or potentials assumed to be valid at particularly high energies and are thus supplemented by
quantum corrections.

\begin{acknowledgments}
\noindent Athanasios Bakopoulos gratefully acknowledges support from ``Atracci\'{o}n de Talento Investigador Cesar Nombela'' of the Comunidad de Madrid under the grant number 2024-T1/COM-31385.
\end{acknowledgments}

\bibliography{Refs}
\bibliographystyle{utphys}
\end{document}